\documentclass[preprint,journal]{vgtc}            % preprint (journal style)

\onlineid{8802}

\preprinttext{To appear in IEEE Transactions on Visualization and Computer Graphics.}

\vgtccategory{Research}

\title{Feature-Aware Space-Filling Curves}

\author{%
  \authororcid{Marius Schmitz}{0009-0005-1067-0483},
  \authororcid{Lars Linsen}{0000-0002-6168-8748}
}

\authorfooter{
  \item
  	Marius Schmitz is with the University of Münster.\\
  	E-mail: marius.schmitz@uni-muenster.de.
  \item
  	Lars Linsen is with the University of Münster.\\
    E-mail: linsen@uni-muenster.de.
}

\graphicspath{{figs/}{figures/}{pictures/}{images/}{./}} % where to search for the images

\usepackage{booktabs}                  % only used for the table example
\usepackage{lipsum}                    % used to generate placeholder text
\usepackage{mwe}                       % used to generate placeholder figures
\usepackage{ccicons}                   % package to be able to use icons from creative commons

\usepackage{mathptmx}                  % use matching math font
\usepackage{amsmath}
\usepackage{amssymb}
\usepackage{algorithm}
\usepackage{algpseudocode}
\usepackage{placeins}
\usepackage[table]{xcolor}
\usepackage{amsthm}

\theoremstyle{remark}

\newtheoremstyle{compact}{2pt}{2pt}{\itshape}{}{\bfseries}{.}{.5em}{}
 
\begin{document}

\abstract{
The linearization of spatial data is usually driven by one of two design goals: space-filling curves (SFCs) favor spatial coherence, while seriation favors attribute coherence.
We argue for a third goal, \emph{feature coherence}: connected regions of similar attribute values should occupy contiguous segments, and only adjacent regions should follow one another.
Feature-coherent linearizations allow segments to be read as structures of the domain, so that selections and comparisons along the ordering become meaningful in domain terms.
This property is relevant wherever linearizations are used for visualization, e.g., for simulation ensembles and parameter sensitivities, spatio-temporal and geospatial data, or medical images.
Our approach recursively bisects the data with a connectivity-constrained hierarchical clustering. It yields \emph{feature-aware linearizations}, in which every region of the hierarchy occupies a contiguous segment by construction, and jump-free \emph{feature-aware space-filling curves} on superblocks of regular grids.
Across 2D and 3D datasets, feature-aware linearizations significantly outperform all compared existing methods when spatial and attribute coherence are of comparable importance.
On synthetic multivariate fields, both keep features far more contiguous than SFCs without placing non-adjacent features side by side, unlike seriation-based orderings, and a multimodal brain scan illustrates hierarchical region selection on real data.
Our code is available at \url{https://github.com/m-schmitz-code/feature_aware_space_filling_curves}.
}

%% Keywords that describe your work. Will show as 'Index Terms' in journal
%% please capitalize first letter and insert punctuation after last keyword

%% A teaser figure can be included as follows
\teaser{
  \centering
  \includegraphics[width=\linewidth]{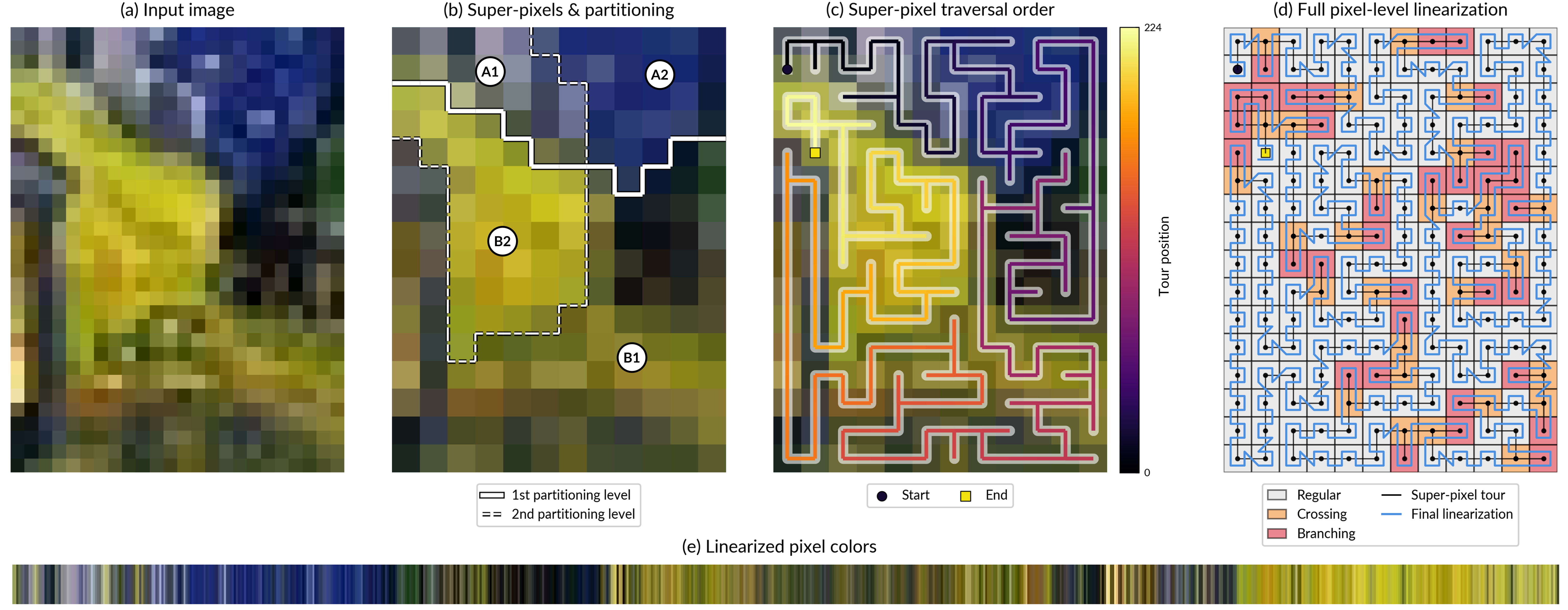}
  \caption{Feature-aware space-filling curve pipeline for a downsampled digital version of van Gogh's painting ``Café Terrace at Night''.}
  \label{fig:teaser}
}

%%%%%%%%%%%%%%%%%%%%%%%%%%%%%%%%%%%%%%%%%%%%%%%%%%%%%%%%%%%%%%%%
%%%%%%%%%%%%%%%%%%%%%% START OF THE PAPER %%%%%%%%%%%%%%%%%%%%%%
%%%%%%%%%%%%%%%%%%%%%%%%%%%%%%%%%%%%%%%%%%%%%%%%%%%%%%%%%%%%%%%%

\firstsection{Introduction}
\maketitle
\label{sec:introduction}

A linearization turns a multidimensional domain into a one-dimensional sequence, in particular to reduce a spatial field to an ordering of its elements. 
Linearizations have been used extensively for visualization purposes, e.g., by rendering the sequence as a compact pixel row, stacked over time steps, or juxtaposed across ensemble members, and enable dense overviews and comparisons where the spatial layout would not fit or would obscure the temporal or parameter dimension~\cite{keim_pixel, motion_rug, temporal_merge_tree, spatiotemporal_1d_projections, data_driven}.
Such a representation is only as good as the ordering beneath it, as a linearization that scatters related elements across the sequence destroys the very structures it is meant to expose.
 
The quality of an ordering is commonly described along two axes:
\emph{attribute coherence} requires elements of similar value to remain contiguous in the sequence, whereas \emph{spatial coherence} requires spatially neighboring elements to remain close.
Existing orderings largely favor one of the two: space-filling curves (SFCs) such as the Hilbert curve~\cite{hilbert} preserve spatial neighborhoods but interleave dissimilar values, while seriation-based orderings such as optimal leaf ordering (OLO)~\cite{liiv_seriation, bar_joseph_olo} group similar values regardless of where they lie in the field.
Topology-based linearizations~\cite{temporal_merge_tree} and data-driven SFCs~\cite{context_based_curve, data_driven} take both into account, but derive the ordering from a tree abstraction or from local merge decisions, and none of them keeps connected features contiguous while also ordering them by spatial adjacency (\cref{sec:related_work}).
 
Reading a linearization means reading its segments: a segment stands for a structure of the domain, and neighboring segments for neighboring structures.
This inference is sound only if features remain intact and no adjacency is invented.
Otherwise, a selection brushed on the display returns a feature only partially, and clusters derived from the ordering merge regions that never touched.
Recent work therefore explicitly marks such distorted neighborhoods for analysts~\cite{rauscher2026visual}.
We introduce a third axis, \emph{feature coherence}, which quantifies how faithfully clusters of the input space are preserved as contiguous segments and whether segments adjacent in the ordering originate from adjacent regions of the domain.
It decides whether the structures visible in a linearization can be trusted, and our evaluation shows that it does not follow from the other two axes.
This benefits linearization-based visualizations of simulation ensembles, parameter sensitivities~\cite{data_driven,iteractive_sensitivity}, spatio-temporal data~\cite{spatiotemporal_1d_projections,motion_rug,temporal_merge_tree}, geospatial data~\cite{spatial_ordering_encoding,rauscher2026visual}, and neuroimaging~\cite{sfc_neuroimaging_data}, which read structures off segments and can adopt feature-coherent orderings without changing their visual design.
The benefit is most immediate where regions are selected through the sequence, as in multimodal medical imaging (\cref{sec:brain}): disconnected regions of similar values, such as separate tumors, must remain separately selectable.
This requirement guides our design, which treats adjacency as a hard constraint rather than a cost (\cref{sec:method}).

Since features admit no canonical definition on general data, we operationalize features as the regions of a hierarchical agglomerative clustering that remain spatially connected. 
Our \emph{chained bisection} constructs the ordering from this hierarchy and requires consecutive regions of every level to be spatially adjacent, so that every region occupies a contiguous segment of the traversal (\cref{fig:teaser}). 
Which features the ordering keeps contiguous is thus determined by the underlying clustering.
This requirement alters the clustering only where a feature can be reached from the rest of the ordering solely through another feature, which is then split into two parts that bracket it (\cref{fig:split-enclosed}).
We derive two variants from this construction: feature-aware linearizations (FALs), which operate at full resolution, and feature-aware space-filling curves (FA-SFCs), which operate on small blocks of elements and are guaranteed to be continuous.

We evaluate our approach on openly available 2D and 3D datasets, synthetic multivariate fields, and a multimodal brain scan.
On the 2D and 3D datasets, both of our variants (FALs and FA-SFCs) achieve significantly higher attribute and spatial coherence than context-based and data-driven space-filling curves.
When both objectives are of comparable importance, FAL outperforms all compared methods.
On the synthetic fields, both keep features far more contiguous than the space-filling curve baselines. 
Although FAL does not guarantee that consecutive elements are adjacent, neither variant places non-adjacent features side by side in any tested sample. In contrast, seriation-based orderings do so in every sample.
In summary, our contributions are:
\begin{itemize}
    \item \emph{Chained bisection}, a traversal that guarantees by
    construction that every region of a connectivity-constrained cluster
    hierarchy occupies a contiguous segment of the traversal.
    \item Two variants resolving its repeated elements: \textit{FALs} at full
    resolution and continuous \textit{FA-SFCs} on superblocks.
    \item \emph{Feature coherence}, measuring how faithfully features survive a linearization, with synthetic experiments showing that attribute and spatial coherence do not capture it.
\end{itemize}

\section{Related Work}
\label{sec:related_work}
We review prior work along three lines: \textit{space-filling curves} and their data-driven variants, in general (\cref{sec:rw_sfc}), and how they are used in visualization (\cref{sec:rw_sfc_vis}), \textit{topology-based linearizations} that explicitly model connected feature regions (\cref{sec:rw_topology}), and general \textit{attribute-based linearizations} of unstructured data and graphs (\cref{sec:rw_attribute}). 
Whereas the first two categories target the linearization of scalar or vector fields, the third comprises more general approaches.

\subsection{Space-Filling Curves}
\label{sec:rw_sfc}
Space-filling curves (SFCs) are continuous surjective functions mapping
the unit interval onto a higher-dimensional domain~\cite{Sagan1994}, the first given by \textit{Peano}~\cite{peano}, whose curve recursively subdivides the domain into $3\times3$ cells.
Two widely used examples in visualization~\cite{motion_rug, spatiotemporal_1d_projections, greencurve, isildr, rauscher2026visual} are the \textit{Hilbert curve}~\cite{hilbert} and the \textit{Z-order (Morton) curve}~\cite{morton}, both of which recursively subdivide a power-of-two grid. 
They differ in their trade-offs: the Z-order curve is computed efficiently by interleaving coordinate bits, while the Hilbert curve rotates and reflects its sub-curves to keep consecutive cells adjacent, offering the strongest locality among the common curves~\cite{moon2001}.

Their discrete realizations produce spatially coherent linearizations of scalar field data~\cite{gotsman_SFC_locality, moon2001}: elements close in space remain close in the ordering, although not every discrete curve achieves this equally well, as the Z-order curve generates long jumps at block boundaries. 
This locality makes SFCs a natural tool for linearization and dimensionality reduction~\cite{owczarek2023}, and we use the Hilbert curve as the reference for spatial coherence in our evaluation.

\subsection{Space-Filling Curves in Visualization}
\label{sec:rw_sfc_vis}
A common use of SFCs in visualization is in pixel-oriented techniques that map large datasets to dense pixel displays~\cite{keim_pixel}.
SFC-based and related linearizations have since been applied to spatio-temporal~\cite{rauscher2026visual,spatiotemporal_1d_projections, motion_rug, temporal_merge_tree, sfc_neuroimaging_data} and ensemble data~\cite{data_driven, iteractive_sensitivity}, where the one-dimensional representation enables compact pixel-based overviews and comparisons across temporal, spatial, or parameter dimensions.

Beyond dense pixel displays, SFCs serve as layout devices in their own right. 
Wattenberg~\cite{wattenberg_sfc_note} connects space-filling visualizations to SFCs to derive treemap-like layouts that remain stable under data changes, and SFCs also guide the layout of graphs~\cite{rapid_graph_layout, greencurve}. 
They further serve as the ordering step of dimensionality reduction: Cutura et al.~\cite{isildr} space a Hilbert-based seriation isometrically to obtain projections free of false neighbors.

Predefined curves are data-unaware, as the traversal is fixed independently of the values being linearized. 
\textit{Data-driven SFCs} instead adapt the traversal to the data. 
This line of work has been developed within visualization and is motivated by concrete tasks, in particular comparative displays of time-dependent and ensemble data, where a single shared ordering is what makes members comparable. 
These curves build on the cover-and-merge construction of Matias and Shamir~\cite{cover_and_merge}, which covers the grid with small circuits and merges them via local edge swaps into a single Hamiltonian cycle.
Dafner et al.~\cite{context_based_curve} obtain a \emph{context-based} SFC by weighting each candidate merge by its cost on the image, so that merging along a minimum spanning tree of the weighted dual graph keeps regions of similar value contiguous.
Zhou et al.~\cite{data_driven} extend this framework to 3D scalar fields and particle data and add an explicit \emph{locality term} to the merge cost, balancing feature preservation against spatial coherence. 
Evers et al.~\cite{iteractive_sensitivity} adapt this construction to parameter sensitivity analysis in simulation ensembles, and Chen et al.~\cite{deep_curve} learn the merge weights with a graph neural network.

Data-driven SFCs thus pursue the same objective as our work, feature preservation together with spatial coherence, and are the closest prior constructions. 
The cover-and-merge framework they inherit, however, imposes two structural limitations that the merge costs cannot overcome. 
First, it produces a single \emph{closed cycle}: a cycle that visits both sides of a feature separating the domain must cross it at least twice, so even an optimal cycle under perfect merge weights splits such a feature into at least two segments. 
Second, the circuits are merged \emph{greedily} along the minimum spanning tree, where each decision considers only the cost of joining two adjacent circuits, so locally optimal merges can accumulate into a traversal that repeatedly leaves and re-enters a coherent region.
The qualitative comparison in Sec.~\ref{sec:eval_scalar_fields} illustrates both effects. 
Learning the merge weights~\cite{deep_curve} can mitigate the second limitation, but only indirectly: the ordering is still assembled from greedy, edge-local decisions, no choice of weights can lift the cyclic closure, and the learning additionally requires sufficient domain-specific training data.
These are not shortcomings of the individual works but consequences of a
framework well suited to its original purpose. Capturing larger coherent
structures, however, calls for an open traversal whose decisions are not
edge-local. We therefore guide our construction by a hierarchical
clustering, which structures the domain globally, and derive from it an
open path rather than a cycle.

\subsection{Topology-Based Linearization}
\label{sec:rw_topology}
Scalar field topology provides a possible model for features: they correspond to connected components of super- or sublevel sets, captured by contour and merge trees~\cite{contour_trees} and ranked by persistence~\cite{topological_persistance}.
Topological landscapes~\cite{topological_landscapes} pioneered the translation of such tree abstractions into simplified spatial representations, and recent work targets topological change over time.
Nested tracking graphs~\cite{nested_tracking_graphs} follow the appearance, merging, and splitting of features along a time axis in graph form, while temporal merge tree maps~\cite{temporal_merge_tree} compute an actual one-dimensional linearization of the merge tree per time step and stack these orderings into a static spatio-temporal visualization, following the stacked-rows format of MotionRugs~\cite{motion_rug} that has been widely adopted and extended~\cite{spatial_rugs, stable_summaries, morevis}.

Topology-based linearizations share our goal of keeping connected features contiguous. The merge-tree linearization used in temporal merge tree maps~\cite{temporal_merge_tree} is genuinely feature-driven and therefore a particularly relevant baseline for our work. 
The ordering, however, is derived from the tree abstraction alone: it reflects how features are nested within one another but considers their spatial arrangement only to a limited extent, and it is defined for a single scalar field. 
Our hierarchical clustering likewise models nested features, while the chain constraint additionally orders them by spatial adjacency. 
Since the clustering operates on attribute vectors, our approach also applies directly to multivariate data.

\subsection{Attribute-Based Linearization}
\label{sec:rw_attribute}

Ordering data elements so that similar ones become adjacent is the classic \emph{seriation} problem, studied extensively in matrix and network reordering~\cite{liiv_seriation, behrisch_matrix_reordering} and closely related to combinatorial linear arrangement problems on graphs~\cite{diaz_layout_survey}.
Orderings are derived spectrally, e.g., from the Fiedler vector of the graph Laplacian~\cite{diaz_layout_survey, greencurve}, via generic dimensionality reduction~\cite{interactive_1d_embedding}, or from hierarchical clustering by traversing the dendrogram leaves, optionally with the \textit{optimal-leaf-ordering (OLO)} step of Bar-Joseph et al.~\cite{bar_joseph_olo}, which minimizes the total dissimilarity between adjacent leaves.

At their core, these approaches sort elements by dissimilarity and require nothing but a distance between them, which makes them applicable wherever no grid structure is available, such as geographic point sets~\cite{spatial_ordering_encoding} and graphs~\cite{rapid_graph_layout}.
The same generality means that position, and therefore spatial relations, enter as a further optimization term rather than as a hard constraint. 
We instead model neighborhood as a hard constraint derived from the neighborhood graph of the data, which guides the chained bisection to move between adjacent clusters. 
Our evaluation shows that our orderings place no non-adjacent features next to each other, whereas attribute-based seriation such as OLO does so in every sample we tested (\cref{sec:multivariate}).

\medskip
In conclusion, no reviewed construction combines a region-contiguity guarantee with spatial coherence: predefined SFCs are data-unaware, attribute-based orderings are not spatially constrained, topology-based linearizations consider spatial arrangement only to a limited extent, and the cover-and-merge construction of data-driven SFCs~\cite{data_driven,
context_based_curve} precludes such a guarantee regardless of the chosen merge costs.

\section{Method}
\label{sec:method}
Our method operates on scalar or multivariate fields given at a discrete number of samples.
A natural strategy would be to optimize the ordering directly, as optimal leaf ordering (OLO)~\cite{bar_joseph_olo} does for a given hierarchy by minimizing the summed distance between adjacent leaves.
There, hierarchy and ordering are built independently: even if a connectivity-constrained clustering yields connected regions at every level, OLO flips children guided by attribute distance alone and can place two equal-valued, disconnected regions side by side.
Moreover, a given hierarchy need not admit any ordering that respects neighborhoods. 
An ordering in which all consecutive elements are adjacent in the neighborhood graph is a Hamiltonian path of that graph, and finding one of minimum attribute cost is, in general, NP-hard~\cite{Garey1979}.

We therefore do not optimize the ordering but constrain it, building hierarchy and ordering together through recursive, graph-constrained bisection. 
Each region is split into two clusters by agglomerative clustering of the attribute vectors, constrained such that both clusters remain spatially connected and consecutive regions of the resulting sequence are graph-adjacent. 
The clustering is altered only where necessary to keep this chain feasible (\cref{eq:modified_linkage}). 
This yields a hierarchy in which, by construction, every region occupies a contiguous segment of the traversal, so that coherent features formed early in the recursion stay together within the linearization.

Where a single element connects a region to both of its neighbors, the traversal passes through it at least twice. 
We call such repeated visits \emph{branchings} from the main track. 
We first introduce \emph{chained bisection} (\cref{sec:bisection}), the recursive construction of hierarchy and traversal described above, and then its two variants, which resolve branchings differently: FAL (\cref{sec:fal}) allows for jumps, whereas FA-SFC (\cref{sec:fa_sfc}) avoids them by constructing the traversal on superblocks.

\subsection{Chained Bisection}
\label{sec:bisection}
Chained bisection operates on a connected, undirected neighborhood graph $G = (V, E)$ derived from the input field, where each node $v \in V$ carries an attribute vector $f(v) \in \mathbb{R}^d$. 
This graph is the minimal model our construction requires.
The construction of $G$ determines which spatial relations the linearization respects.
For grid-structured data, we connect each element to its axis-aligned neighbors, but other choices are possible. 
For a grid with a sampling hole, for instance, edges may either span the hole or be cut by it. 
For unstructured data, $G$ can be a $k$-NN graph, provided $k$ is chosen such that it is connected.
FAL applies to any such graph, whereas FA-SFC relies on superblocks and precomputed local patterns, which we have derived and validated for 2D and 3D grids (\cref{sec:fa_sfc}).
We therefore evaluate both on 2D and 3D grids and leave other neighborhood models and data types to future work.
Chained bisection builds the cluster hierarchy and the traversal in a single top-down pass, as detailed next and summarized as pseudocode with inputs and outputs in  the supplemental material.

We define a \emph{region} as a non-empty subset $R \subseteq V$ that induces a connected subgraph of $G$.
A \emph{partition} $P = \{R_1, \ldots, R_k\}$ is a set of regions that covers $V$ and whose regions are pairwise disjoint,
\[
\bigcup_{i=1}^{k} R_i = V \qquad \text{and} \qquad R_i \cap R_j = \emptyset
\quad \forall\, i \neq j.
\]
A \emph{traversal} of $P$ is an ordered sequence $S = (i_1, \ldots, i_\ell)$ with $i_j \in \{1, \ldots, k\}$ that visits every region at least once and satisfies the \emph{adjacency constraint}
\[
N(R_{i_j},\, R_{i_{j+1}}) \neq \emptyset \quad \forall\, j = 1, \ldots, \ell-1,
\]
where $N(R_i, R_j) = \{\{a,b\} \in E \mid a \in R_i,\, b \in R_j\}$ denotes the set of edges between two regions. 
This ensures that consecutive regions in the traversal are connected in $G$. The graph thereby acts as a hard admissibility condition on the ordering rather than as a cost term.

\begin{figure}[htb!]
    \centering
    \includegraphics[width=1\linewidth]{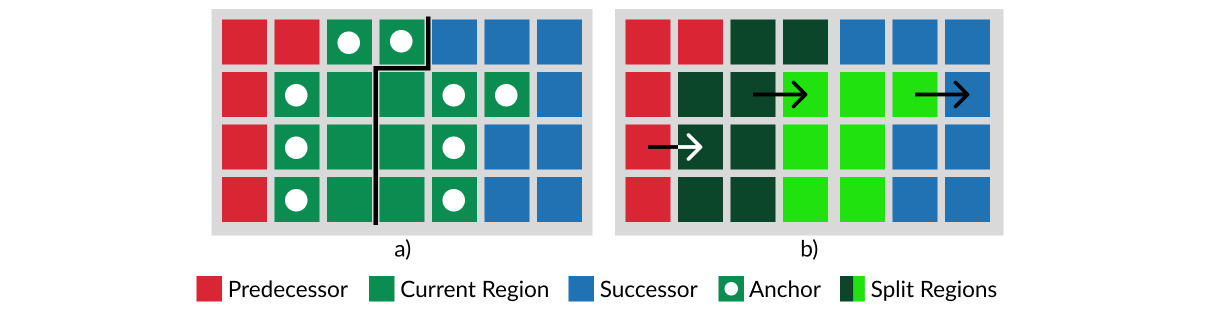}
    \caption{Regular split of a region (green).
    (a) $A_\mathrm{entry}$ and $A_\mathrm{exit}$ in white, the black line
    marking the unconstrained cut.
    (b) The resulting subregions (light and dark green), arrows showing the
    traversal.}
    \label{fig:split-regular}
\end{figure}

\begin{figure}[htb!]
    \centering
    \includegraphics[width=1\linewidth]{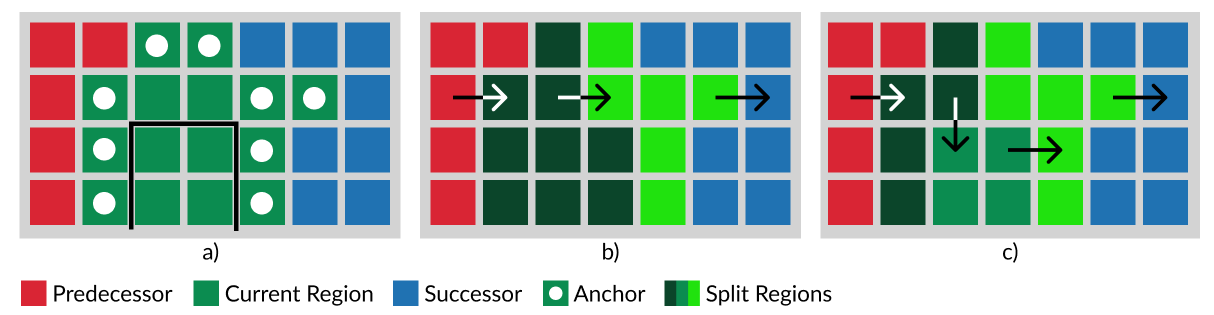}
    \caption{Split with an enclosed feature.
    (a) The anchor sets (white) lie on the outer boundary, the black line marks
    the unconstrained cut, which follows the enclosed feature's boundary.
    (b) The constrained agglomeration instead splits the enclosing feature into
    two parts (light and dark green).
    (c) The next split recovers the enclosed feature.}
    \label{fig:split-enclosed}
\end{figure}

\begin{figure}[htb!]
    \centering
    \includegraphics[width=1\linewidth]{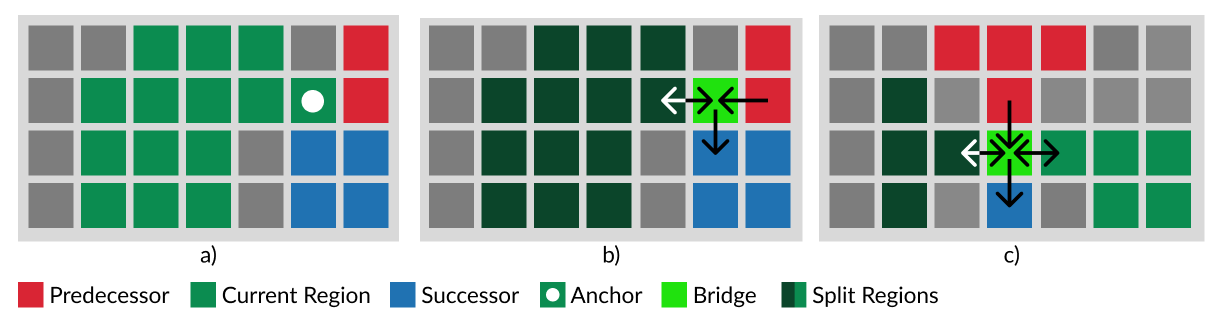}
    \caption{Bridging. (a) A region (green) is joined to predecessor and successor through a single node.
    (b) It is split off as a singleton bridge. Arrows show the traversal passing through it twice.
    (c) A separate scenario where the bridge splits the region into two disconnected branches.}
    \label{fig:split-bridge}
\end{figure}

Our algorithm constructs such a traversal by recursively partitioning the graph, starting from $P = \{V\}$ and repeatedly bisecting the largest region by node count until all regions are singletons.
\Cref{fig:split-regular,fig:split-enclosed,fig:split-bridge} illustrate its three central cases: a regular bisection, the bisection of a nested feature, and the bridging case.
We prioritize the largest region so that a coarse structure is resolved early on, when regions are still large and internally well-connected.
A larger region exposes more candidate splits that satisfy the adjacency constraint, giving the partitioning greater freedom to follow the feature geometry rather than being forced into topologically constrained cuts. 
When multiple regions share the same size, the sequence in which they are processed does not affect this reasoning, and they may be bisected in any order.

The largest region $R_i$ is selected by node count, and its position $i$ in the traversal $S$ determines its predecessor and successor. 
This index is well-defined because the construction maintains the invariant that any region that is still splittable, meaning it contains more than one node, occurs exactly once in $S$. 
The only regions that appear multiple times are bridge connectors, introduced below, which are singletons by construction and therefore never selected for splitting.
Selecting the largest region thus always identifies a unique position in the traversal. 
Each iteration replaces that single occurrence and grows the partition by at least one region, so the recursion terminates once all $|V|$ regions are singletons.
Throughout, replacing an index $i$ in $S$ by a subsequence $(j_1, \ldots, j_p)$ denotes splicing the subsequence into $S$ at the position of $i$, leaving all other entries unchanged.

At each iteration, the largest region $R_i \in P$ is split into two non-empty connected subregions $R_{i'}$ and $R_{i''}$.
The traversal sequence is updated locally by replacing the index $i$ with $(i', i'')$,
\[
\ldots, i-1,\, i,\, i+1, \ldots \;\rightarrow\; \ldots, i-1,\, i',\, i'',\, i+1, \ldots
\]
To preserve the adjacency constraint after splitting, we define entry and exit anchor sets within $R_i$. 
For $1 < i < k$, these are
\begin{equation}
\begin{aligned}
A_{\mathrm{entry}} &= \{v \in R_i \mid \exists v' \in R_{i-1} : \{v', v\} \in E\}, \\
A_{\mathrm{exit}}  &= \{v \in R_i \mid \exists v' \in R_{i+1} : \{v, v'\} \in E\}.
\end{aligned}
\end{equation}
For boundary regions, which lack a predecessor or successor, all nodes in $R_i$ are valid entry or exit anchors, respectively, i.e., $A_{\mathrm{entry}} = R_i$ or $A_{\mathrm{exit}} = R_i$. 
A valid split requires that $R_{i'}$ is connected to the predecessor $R_{i-1}$ by containing at least one node of $A_{\mathrm{entry}}$, while $R_{i''}$ is connected to the successor $R_{i+1}$ by containing at least one node of $A_{\mathrm{exit}}$.
Such a pair exists unless a single node connects $R_i$ to both of its neighbors, a degenerate case we treat separately below.

\noindent\newline
\textbf{Constrained Partitioning.}
Unless entry and exit anchors coincide in a single node, a split without a branch in the main traversal is possible, and we construct it with an agglomerative clustering restricted to the nodes within the region.
Throughout, we use \emph{Ward linkage} on Euclidean attribute distances as the merge cost $\Delta$, and, as in connectivity-constrained clustering, only merge clusters that are adjacent in $G$, so that both resulting clusters are connected.
We modify this linkage cost to additionally ensure the chain constraint and leave it unchanged otherwise.
The construction generalizes to any linkage criterion, but Ward gives compact, balanced regions that follow the feature geometry.

Starting from singleton clusters, we iteratively perform the admissible merge of lowest cost until only two clusters remain.
For a valid split, one cluster must connect to the predecessor and the other to the successor.
We therefore reject merges of two clusters $A$ and $B$ that would put all anchors $A_{\mathrm{entry}} \cup A_{\mathrm{exit}}$ into a single cluster by using
\begin{equation}
\Delta_m(A,B) =
\begin{cases}
\infty & \text{if } A_{\mathrm{entry}} \cup A_{\mathrm{exit}} \subseteq A \cup B, \\
\Delta(A,B) & \text{otherwise.}
\end{cases}
\label{eq:modified_linkage}
\end{equation}
This changes the clustering only where the chain constraint would otherwise be broken. 
Both final clusters then contain anchors and can be ordered such that the first contains an entry and the second an exit anchor. 
If both orders are valid, we choose the one whose subregions are closer in mean attribute vector to the adjacent predecessor and successor.
\Cref{fig:split-regular} shows the regular case: every border node of $R_i$ is an anchor, and the split keeps anchors on either side.

The modified cost $\Delta_m$ assigns infinite cost to a merge that would unite all anchors.
It changes the outcome relative to unconstrained clustering only when the unconstrained split is itself invalid, which is the case it is designed to handle: a feature enclosed by another within the current region, whether globally surrounded or cut off from the neighbors of $R_i$ by earlier bisections, is reachable from the anchors only through the enclosing feature.
\Cref{fig:split-enclosed} shows this case: containing no anchor candidate itself, the enclosed feature would be cut off from the chain by the cut that unconstrained clustering produces.
The constrained agglomeration therefore cannot form that cluster and instead splits the enclosing feature into two parts that bracket the enclosed one.
Being coherent, the enclosed feature is typically merged early and thus stays intact within one part.
The next bisection then operates on the subregion containing the enclosed feature, which now holds an anchor and can be split without violating the adjacency constraint.

The constrained agglomeration yields a valid split unless entry and exit anchors coincide in a single node. 
Since no cluster may contain all anchors, they remain distributed over at least two clusters, and since the induced subgraph on $R_i$ is connected, an admissible merge of two adjacent clusters remains available until only two clusters are left.
Neither of these contains all anchors, so they can be ordered as required above. 
The test only needs the number of anchors per cluster and adds constant cost per merge. 
If only one anchor constraint is active, because $R_i$ is the first or last region in the traversal, the modified cost reduces to standard Ward linkage, $\Delta_m = \Delta$, and any bisection is valid.

\noindent\newline
\textbf{Bridging.}
No valid split exists if $|A_{\mathrm{entry}}| = |A_{\mathrm{exit}}| = 1$ and the same single node in $R_i$ connects to both $R_{i-1}$ and $R_{i+1}$, so that no anchor pair separates entry from exit. \Cref{fig:split-bridge} illustrates the case and its resolution.
In this case, we introduce a local bridging step: with $v_b$ being the shared connector node, we set $R_{i'} = \{v_b\}$ and $R_{i''} = R_i \setminus R_{i'}$, yielding the extended traversal
\[
\ldots,\; i{-}1,\; i',\; i'',\; i',\; i{+}1,\; \ldots
\]
and thus a branch from the main track.

If removing $v_b$ disconnects $R_{i''}$, each of its connected components
forms a branch of its own, and the traversal returns to $v_b$ after each of
them, i.e., $i', C_1, i', C_2, i'$ for two components.
Each component is connected and adjacent to $v_b$, so all regions remain
connected and the chain constraint holds.
Since $R_{i''}$ (or each of its components) now has $R_{i'}$ as both predecessor and successor, the same anchoring condition applies recursively: if $R_{i''}$ connects to $R_{i'}$ through only a single node, another bridge is introduced, producing a structure of the form $i', i'', i''', i'', i'$.
If instead $R_{i''}$ is a wide region rather than a thin strip, it shares multiple edges with $R_{i'}$, and a regular constrained bisection becomes possible again.
Bridges thus arise only where a region connects to both of its neighbors through the same single node, whereas all other regions follow the regular feature-driven split.

\noindent\newline
\textbf{Runtime Optimization.}
The computational bottleneck of chained bisection is the agglomerative clustering step: every bisection performs a constrained agglomeration over all nodes of the current region, and since the recursion covers the full partition hierarchy, this cost accumulates for large graphs.
The algorithm effectively computes a hierarchical clustering top-down while, for every step, performing a separate bottom-up clustering with updated anchor sets.
However, the next split in the otherwise discarded hierarchy may still be valid for the updated subregion and its constraints, which we exploit by caching the hierarchy rather than discarding it.
Before recomputing, we check whether that split satisfies the chain constraint for the current anchor sets, which requires only a linear scan of each node's neighborhood until a border node is found and is therefore substantially cheaper than a full recomputation.
If it does, the cached split is applied. 
Otherwise, the hierarchy is recomputed from scratch with the updated anchors.

\subsection{Balancing Coherence via Attribute-Position Blending}
\label{sec:feature_blend}
The chained bisection above already produces usable orderings from the attribute vectors and the graph alone, with feature coherence driven by the clustering cost and spatial coherence by the graph constraint.
This subsection introduces an \emph{optional} extension that does not change the construction but gives explicit control over the balance between the two objectives, and that we found to improve results in practice.

The trade-off it addresses is intrinsic to the data: feature coherence favors orderings that follow one feature continuously before transitioning to the next, while spatial coherence favors orderings that cover a contiguous spatial area before moving on, as classical space-filling curves do.
Both can be satisfied simultaneously when the data is spatially organized, but when features extend across large or disconnected regions, improving one necessarily compromises the other.
A further complication arises in homogeneous regions, where attribute differences between neighboring nodes vanish and a purely attribute-driven ordering becomes arbitrary, often resulting in low spatial coherence and visible artifacts~\cite{data_driven}.

To make this balance controllable, we augment the attribute vector with a spatial position term, weighted by a parameter $\alpha \in [0,1]$.
The blending affects only the clustering cost, leaving the graph constraint and therefore the set of admissible orderings unchanged.
Given per-node attributes $f(v) \in \mathbb{R}^d$ and spatial coordinates $p(v) \in \mathbb{R}^q$, we apply min-max normalization to both parts, yielding $f_{mm}(v)$ and $p_{mm}(v)$, and construct the combined attribute vector as
\begin{equation}
    \tilde{f}(v) = \left[ \sqrt{\frac{1-\alpha}{d}} \cdot f_{mm}(v)
    \;\Big|\;
    \sqrt{\frac{\alpha}{q}} \cdot p_{mm}(v) \right],
\label{eq:blending}
\end{equation}
where $[\,\cdot \mid \cdot\,]$ denotes concatenation.
The factors $1/d$ and $1/q$ normalize each part by its dimensionality, so that both blocks contribute to the squared distance on a comparable scale, independent of how many dimensions each occupies, and the square roots ensure that $\alpha$ acts linearly at the level of squared Euclidean distances, on which Ward linkage and the orientation step operate.
For data structured on a regular grid, $p(v)$ is simply the pixel or voxel coordinate. For unstructured data, an appropriate coordinate system must be chosen.

Setting $\alpha = 0$ recovers the bare attribute-driven linearization, $\alpha = 1$ produces a spatially coherent ordering independent of attribute content, and intermediate values balance the two.
Lower values suffice for data with compact, spatially localized features, while higher values restore spatial coherence where features spread across large or disconnected regions.
We set $\alpha = 0.2$ by default and discuss the effects of different values in the supplemental material.

\subsection{Feature-Aware Linearization}
\label{sec:fal}
Performing the bisection until all regions are singletons yields a complete
traversal. It consists of a main track, in which every node is visited
once, and branches introduced by bridging steps. Since a branch can itself
narrow to a single node, bridges may be nested, and every bridge node is
visited more than once. By construction, consecutive regions are
graph-adjacent on every level of the hierarchy, so the traversal moves only
along edges of $G$.

A linearization, however, must visit every node exactly once, so the branches have to be resolved.
Our \emph{feature-aware linearization} (FAL) does so by retaining only the first occurrence of each node.
This makes both cases of the construction uniform: a regular split replaces one entry of the ordering by two consecutive entries, and a bridging step, whose repeats are dropped, likewise replaces it by consecutive entries.
Every region of the hierarchy, at every level of the recursion, therefore occupies a contiguous segment of the final ordering.
Adjacency, in contrast, is broken where a branch ends: the traversal returns there to the bridge node, and dropping this repeated visit leaves a gap.
The element following the gap is a neighbor of the bridge node, whereas the element preceding it ends the branch and neighbors the innermost bridge within it, which coincides with the bridge node only if the branch contains no nested bridges.
A jump thus leads back to the neighborhood of the bridge at which its branch departed rather than to an arbitrary position, but its length is not bounded, as it spans all nested branches.
All regions above the level where the bridge was introduced remain adjacent to their neighbors, and only the subregions on either side of the jump become consecutive without being adjacent.

Both properties concern the constructed regions. 
Whether a jump falls within or between features of the data depends on their geometry: bridges arise only where a region connects to its neighbors through a single node, so jumps occur only at such connections. 
In our synthetic evaluation (\cref{sec:multivariate}), we observed that the designed features are resolved without placing non-adjacent features next to each other.

\subsection{Feature-Aware Space-Filling Curves}
\label{sec:fa_sfc}
\emph{Feature-aware SFCs} (FA-SFC) remove these jumps entirely, at the cost of resolving the hierarchy on superblocks rather than on individual elements.
Consecutive elements are always 8-neighbors (26-neighbors in 3D), and diagonal steps occur only within a superblock, so consecutive superblocks always share a face.

We first aggregate the input field into $2{\times}2$ (2D) or $2{\times}2{\times}2$ (3D) superblocks, each assigned the mean attribute vector of its constituent nodes and inheriting the adjacency structure of the original grid. 
Fields with odd length in any dimension are cropped or interpolated to the nearest even size.

Chained bisection on the superblock graph yields a main track, in which each superblock is visited exactly once, and a set of branches.
Each branch departs from and returns to a \emph{crossing point}, i.e., a superblock that acts as a bridge node (\cref{sec:bisection}).
If removing it disconnects the region it bridges, every disconnected part forms a branch of its own (\cref{fig:split-bridge}~(c)).
A branch thus starts and ends at the same crossing point, so a jump-free traversal of it must form a loop.
At full resolution, this loop must leave from and return to a single node, so FAL keeps contiguity and gives up adjacency, whereas FA-SFC keeps adjacency by returning through another element of the crossing superblock.

Each \textit{main-track} superblock is linearized by ordering its constituent nodes according to the ingoing and outgoing directions of the traversal at that superblock.
In 2D, the traversal enters on one of four faces and exits on one of the three remaining faces, giving $4 \times 3 = 12$ combinations, and for each of them a lookup table specifies a local ordering of the four nodes that begins on the ingoing face, ends on the outgoing face, and visits all four exactly once.
Matching entry and exit faces while covering every node is not always possible with axis-aligned moves alone, so the local orderings may connect diagonally neighboring nodes, whereas the bisection itself operates on the axis-aligned graph $G$ of \cref{sec:bisection}.
Diagonal steps arise in the same way in other discrete space-filling curve constructions, such as the Z-order curve, and we do not count them as discontinuities.
Crossing points extend this by attaching branches to any non-empty subset of the two faces left unused by the main-track pair, giving $2^2 - 1 = 3$ configurations and hence $4 \times 3 \times 3 = 36$ crossing-point configurations in 2D.
In 3D, the same scheme yields 450 configurations, still small enough to enumerate.
Since each entry can be verified independently of its neighbors, we construct the tables by brute force and provide them with the code in the supplemental material.

Branches are resolved with the Hamiltonian cycle construction of Zhou et al. \cite{data_driven}, which covers each branch superblock with a cycle and merges adjacent cycles along a spanning tree. 
Since the construction admits any spanning tree, adding the crossing point as a leaf shows that the cycle always keeps an edge on the face toward it.
Cutting the cycle at this edge yields an open ordering that starts and ends next to the crossing point and integrates seamlessly into its local ordering.
As the cycle covers the branch as a whole, nested branches require no separate treatment, but the ordering within a branch follows this construction rather than the hierarchy.
\Cref{fig:teaser} shows examples of main-track and crossing-point orderings as well as the resulting integration of a branch.

The Hamiltonian cycle construction we build on is implemented only for 2D and 3D grids, the standard cases for spatial scalar and volumetric data, and we restrict our FA-SFC accordingly.
The same scheme generalizes to higher dimensions, but the number of traversal configurations grows combinatorially, so the local orderings would have to be derived from a closed scheme rather than enumerated. We leave this to future work. 

\section{Coherence Metrics}
\label{sec:eval_metrics}
Scalar field linearizations can be evaluated along multiple axes, of which attribute and spatial coherence are the two most central: attribute coherence measures the degree to which positions that are close in the 1D sequence remain similar in data value, and spatial coherence the degree to which they remain close in space.
Following prior work~\cite{context_based_curve, data_driven, deep_curve}, we measure both using autocorrelation.

\noindent\newline
\textbf{Metric definitions.}
Given a $d$-dimensional scalar field $f:[1,\dots,n]^d \rightarrow \mathbb{R}$ and a linearization $l:[1,\dots,n]^d \rightarrow [1,\dots,n^d]$, the autocorrelation of a value sequence $[x_1,\dots,x_r]$ at shift $s \ll r$ is the Pearson correlation between $[x_1,\dots,x_{r-s}]$ and $[x_{s+1},\dots,x_r]$, where a higher value indicates that nearby positions in the sequence carry similar values.
\textit{Attribute coherence} is the autocorrelation of the linearized scalar field values $[f(l^{-1}(1)),\dots,f(l^{-1}(n^d))]$, and \textit{spatial coherence} the autocorrelation of the linearized distances to the origin $[\lVert l^{-1}(1)\rVert_2,\dots,\lVert l^{-1}(n^d)\rVert_2]$.
We adopt these metrics as the established measures for this task, allowing direct comparability with prior work, while noting that the distance-to-origin term captures radial rather than full spatial locality.

\noindent\newline
\textbf{Trade-off plots.}
The two metrics describe a trade-off rather than a single optimization target.
In a grayscale image, for instance, sorting the intensity values attains
close to maximal attribute coherence, but its spatial coherence depends on the
image and is low unless the image shows an intensity gradient. The Hilbert
curve, in contrast, attains high spatial coherence but ignores the attributes,
so its attribute coherence is only what the spatial smoothness of the image
provides. We therefore display both metrics in a joint plot. To this end, we
aggregate each autocorrelation curve into a single value by averaging over
all shifts up to $5\%$ of the linearization length. The full curves are
provided in the supplemental material. Since the extent to which both metrics
can be attained depends on the image structure, we normalize the scores
per image as differences relative to the Hilbert curve, placing it at the
origin. The plot shows the mean over all samples per method, together with an
ellipse of one standard deviation (top of \cref{fig:coherence_comparison}).

\noindent\newline
\textbf{Method comparison.}
Which method is preferable depends on the goal of the visualization. We
express this preference by a parameter $\beta \in [0,1]$, ranging from pure
attribute coherence ($\beta = 0$) to pure spatial coherence ($\beta = 1$),
and score each linearization by $C(\beta) = \beta \cdot c_s + (1-\beta)
\cdot c_a$, where $c_s$ and $c_a$ are the normalized spatial and attribute
coherence. Of particular interest is the range, where both
objectives matter and which feature-aware orderings target. We sweep $\beta$
and, at every tested value, determine the method with the highest mean score.
We test it against every other method using paired Wilcoxon signed-rank tests on the per-image scores, Holm-corrected over tested weightings and comparisons, so that the reported intervals hold simultaneously.
The winning method is drawn as a thick line over its winning range, and every
method not significantly worse than the winner as a thin line over the same
range (bottom of \cref{fig:coherence_comparison}). Where no thin lines appear, the winner is significantly better than
all other methods.

\section{Coherence Evaluation}
\label{sec:eval_scalar_fields}
\begin{figure}[htb!]
    \centering
    \includegraphics[width=1\linewidth]{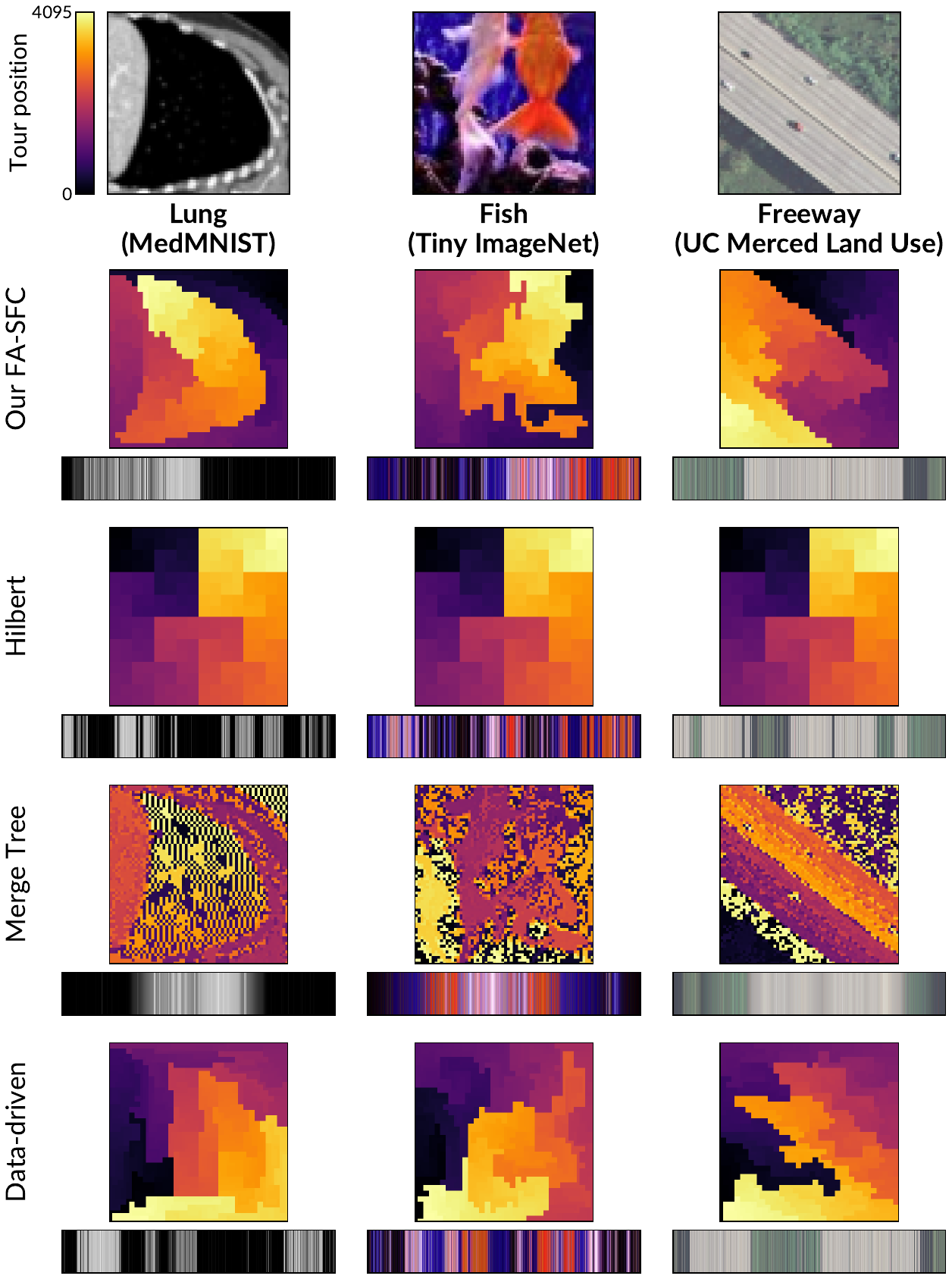}
    \caption{Comparison of three 2D examples \cite{hilbert, temporal_merge_tree, data_driven}. Color encodes each pixel's position in the ordering. The values are shown as a strip in the ordering sequence below. All linearizations use grayscale intensities.}
    \label{fig:linearization_examples}
\end{figure}

We first compare our approaches against the established baselines for scalar field linearization along the axes of attribute and spatial coherence: Hilbert, Z-order, scanline, merge tree maps~\cite{temporal_merge_tree}, context-based curves~\cite{context_based_curve}, and data-driven curves~\cite{data_driven}.
All of these are defined on scalar fields. Multivariate fields follow in \cref{sec:multivariate}.
 
We exclude seriation-based orderings such as OLO.
In contrast to the methods above, they do not traverse the field but return a permutation unconstrained by the grid.
Folding position into the dissimilarity makes a seriation ordering locally smooth and competitive on the autocorrelation metrics, while the few junctions it creates between disconnected regions allow it to optimize attribute coherence further than approaches respecting the spatial structure could.
What sets seriation apart is thus a global property that autocorrelation does not capture, and we defer the comparison to \cref{sec:multivariate}.
 
We evaluate on openly available datasets. 
In 2D, we use Fashion-MNIST ($28 \times 28$)~\cite{fashionMNIST}, Tiny ImageNet ($64 \times 64$)~\cite{tinyImageNet}, UC Merced Land Use ($256 \times 256$)~\cite{UCLandUsageDataset}, and the twelve 2D subsets of MedMNIST ($64 \times 64$)~\cite{medmnistv1, medmnistv2}, sampling up to 1000 images per dataset.
As \cref{fig:linearization_examples} shows, these datasets cover a range of feature structures and levels of complexity. We use each dataset at its native resolution.
Tiny ImageNet, UC Merced Land Use, and parts of MedMNIST consist of RGB images, which we convert to grayscale using the average brightness, so that all approaches operate on scalar intensity values.
In 3D, we use the six 3D subsets of MedMNIST ($28\times 28 \times 28$), which comprise volumes of organs, vessels, and synapses and thus cover a wide variety of structures.
Here, we sample 100 volumes per subset.
 
For the data-driven curves, we use the MATLAB implementation of Zhou et al.~\cite{data_driven} with the recommended default of $0.1$ for their locality parameter, and additionally a setting of $0$, which reduces the construction to the context-based curves of Dafner et al.~\cite{context_based_curve} without the locality term.
The original implementation of temporal merge tree maps is available only within the Inviwo framework, so we re-implemented the base version without the temporal alignment as faithfully as possible.
Unlike our re-implementation of the data-driven curves for multivariate data (\cref{sec:multivariate}), which we validate against the original implementation in the supplemental material, we could not validate it quantitatively.

\subsection{Results}
\begin{figure}[htb!]
  \centering
  \includegraphics[width=1\linewidth]{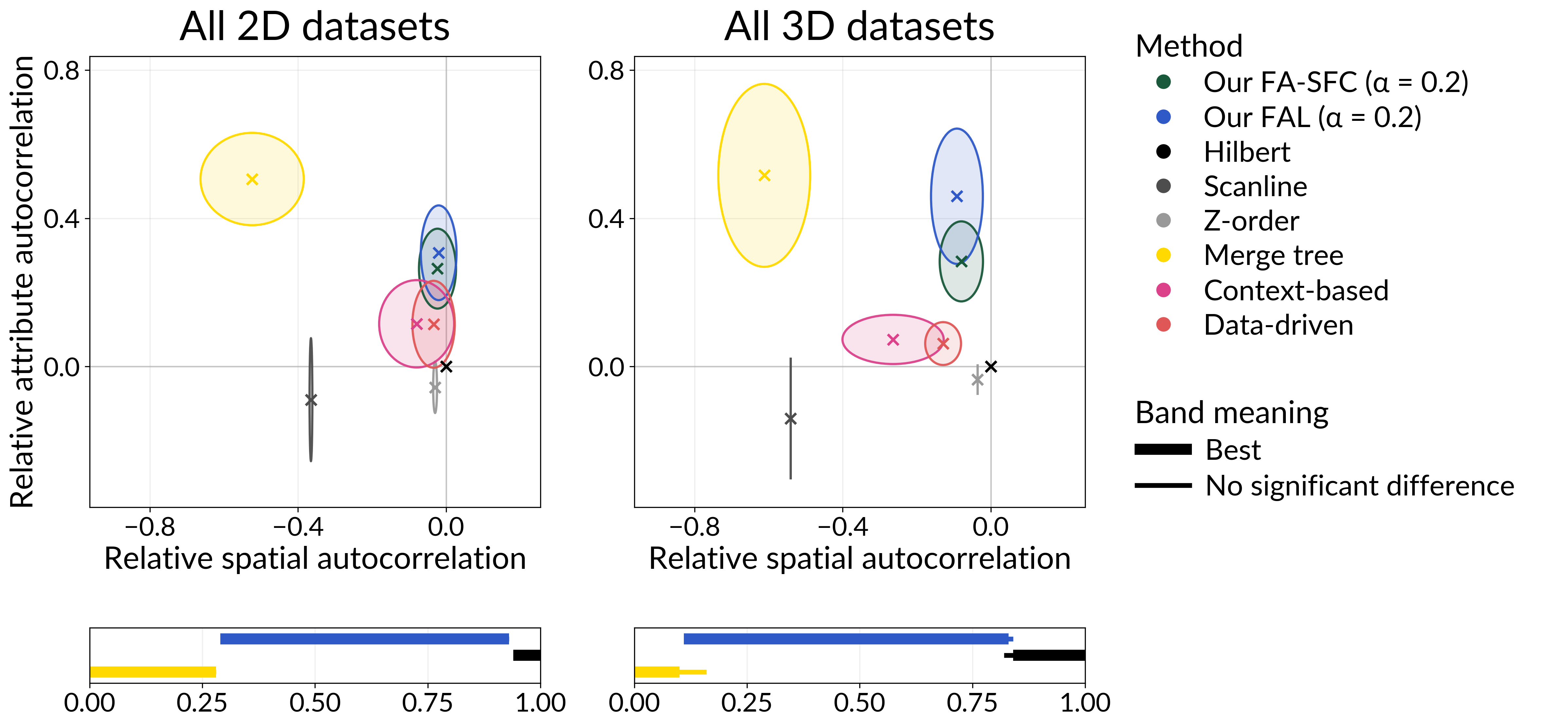}
  \caption{Quantitative comparison of all methods on 2D and 3D data. \textit{Top}: coherence scatter plots with spatial (x) against attribute coherence (y), relative to the Hilbert baseline, where each method is shown as its mean with an ellipse of $\pm$ one standard deviation. Our variants lie above and to the right of the context-based and data-driven SFCs. \textit{Bottom}: the corresponding $\beta$-sweep, with a thick line where a method attains the highest mean combined score $C(\beta)$ and a thin line where it is not significantly worse. FAL leads the intermediate range of weightings.}
  \label{fig:coherence_comparison}
\end{figure}

\Cref{fig:coherence_comparison} reports the autocorrelation-based coherence results for 2D and 3D, aggregated over the images of all corresponding datasets and relative to the Hilbert baseline.
We structure the analysis along three questions: how much attribute coherence our construction gains over existing SFCs and at what cost in spatial coherence, how our two variants differ, and which method is preferable for which weighting of the two objectives.
All differences reported below are statistically significant (paired Wilcoxon signed-rank tests on the per-image scores, Holm-corrected, $p < 10^{-3}$). 
The values discussed can be read from \cref{fig:coherence_comparison}. 
The supplemental material lists them explicitly, together with the test statistics and effect sizes.

The established methods span the trade-off.
The merge-tree linearization occupies its attribute-oriented end, gaining about $0.5$ in attribute coherence over Hilbert in both settings, the highest among the compared methods, and losing about $0.5$ in spatial coherence in 2D and $0.6$ in 3D.
Z-order and scanline remain behind Hilbert on both axes and are reported for completeness only.
The context-based and data-driven SFCs gain about $0.11$ in attribute coherence over Hilbert in 2D while giving up between $0.03$ and $0.08$ in spatial coherence. 
In 3D they gain only about $0.06$ to $0.07$ and give up between $0.13$ and $0.26$.
Our FAL gains about $0.31$ in attribute coherence in 2D and about $0.46$ in 3D, at a spatial coherence between that of the data-driven curves and Hilbert, which the blending parameter $\alpha$ can shift further in either direction (\cref{sec:feature_blend}).

These results can be observed qualitatively in \cref{fig:linearization_examples}.
The merge-tree linearization produces smooth, gradient-like sequences, but its ordering jumps across the field.
The Hilbert curve traverses the field in a regular pattern, but its sequence reveals no data structure.
The data-driven curves preserve more structure while remaining spatially smooth, but they illustrate both limitations discussed in \cref{sec:related_work}.
First, the greedy, edge-local merges split regions that form a single coherent area, such as the dark region of the lung in the first example, into several segments.
Second, the cyclic closure forces the curve to cross any region that spans the entire field at least twice, which splits the freeway in the third example into two parts.
Our FA-SFC keeps both regions intact, which contributes to its significantly higher attribute coherence. 

Despite its jumps, FAL attains nearly the same spatial coherence as the jump-free FA-SFC, which is slightly ahead only in 3D.
FA-SFC is weaker in attribute coherence, as the superblock aggregation loses detail at feature borders, where mixed superblocks can place individual elements far from their feature in the ordering (cf.~\cref{fig:multivariate_example}).
This gap widens in 3D, consistent with the volumetric superblocks aggregating eight elements instead of four.
The loss is a structural trade-off of superblock-based construction, shared by the context-based and data-driven SFCs, and FA-SFC still gains about $0.26$ in attribute coherence over Hilbert in 2D and $0.28$ in 3D.

The combined score makes the trade-off explicit (\cref{fig:coherence_comparison}, bottom).
The merge-tree linearization attains the highest score only for strongly attribute-oriented weightings, i.e., for $\beta < 0.29$ in 2D and $\beta < 0.11$ in 3D, and Hilbert only for $\beta > 0.93$ in 2D and $\beta > 0.83$ in 3D, FAL attains it everywhere in between.
All significance statements hold jointly over all tested weightings and comparisons.

\noindent\newline
\textbf{Takeaways.}
Two findings stand out.
First, the intermediate part of the trade-off, in which spatial and attribute coherence are of comparable importance, is occupied by our construction: for $\beta \in [0.29, 0.93]$ in 2D and $\beta \in [0.17, 0.81]$ in 3D, FAL is significantly better than every other method, and thus leads across more than half of the weighting space in both settings.
Second, compared to their closest baselines, the context-based and data-driven SFCs, both of our variants improve attribute and spatial coherence simultaneously, with a large effect in attribute coherence and a small (2D) to large (3D) effect in spatial coherence, so the gain in attribute coherence is not traded for spatial coherence.
The qualitative comparison, however, points to a difference that these scores capture only indirectly: whether a coherent region of the field remains a single segment of the ordering.

\section{Feature Coherence on Multivariate Fields}
\label{sec:multivariate}
Attribute and spatial coherence are local statistics along the sequence.
They do not assess whether connected features remain contiguous, as the split lung and freeway regions in \cref{fig:linearization_examples} illustrate, nor whether the arrangement of features in the ordering reflects their neighborhood in the field.
We evaluate this on multivariate data, where features are defined by attribute vectors rather than by a single value, which makes them harder to recover and brings the setting closer to actual use cases.
Quantifying feature coherence requires a ground truth that follows from the attributes.
Synthetic fields provide it exactly: feature regions are known by construction, and any fragmentation is attributable to the ordering alone.
We therefore carry out the quantitative comparison on synthetic 2D fields and complement it with a 3D multivariate brain scan, where we assess the recovery of annotated regions qualitatively.

\subsection{Measuring Feature Coherence}
\begin{figure}[htb!]
    \centering
    \includegraphics[width=1\linewidth]{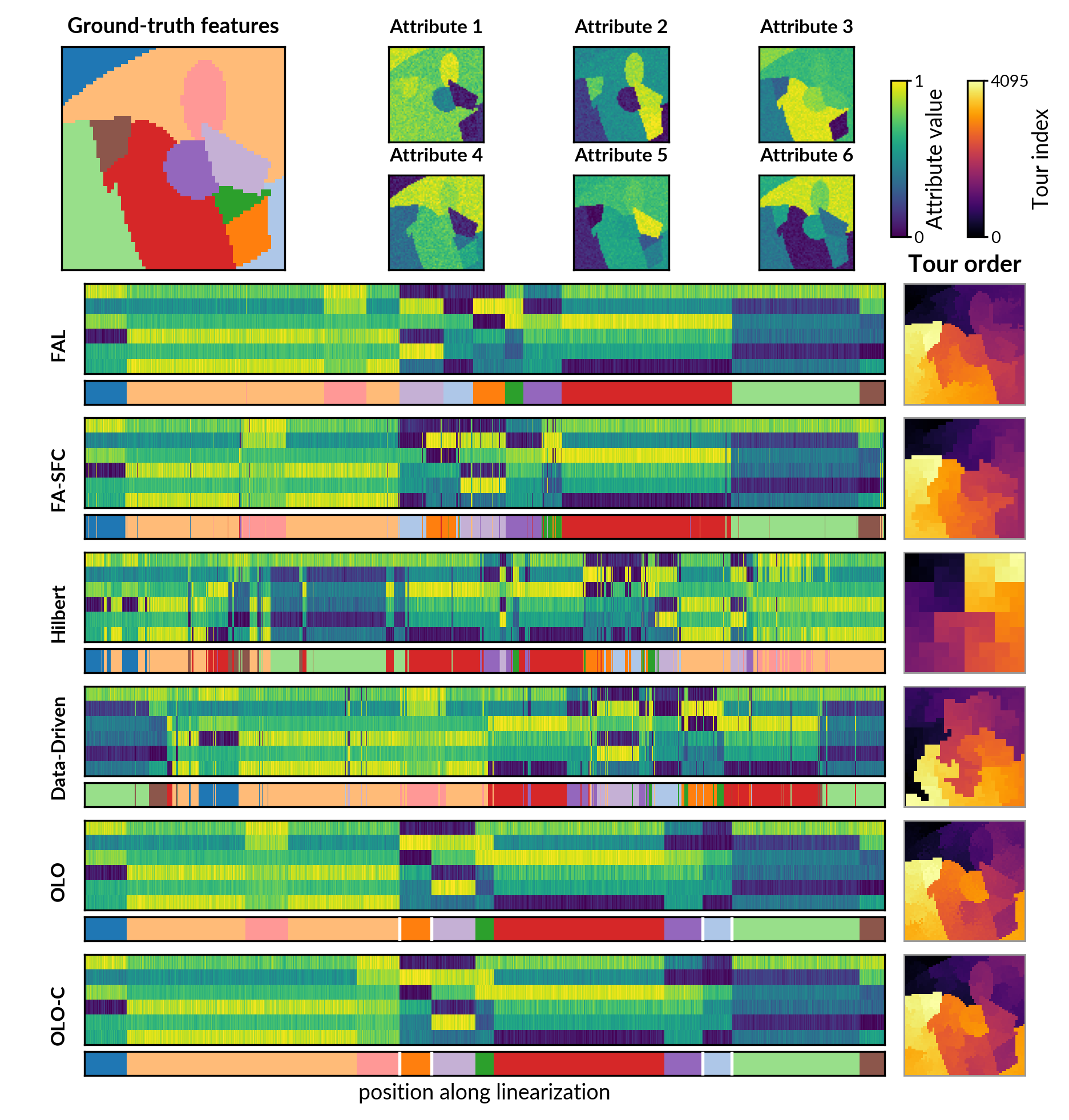}
     \caption{Linearization of a synthetic multivariate field. \textit{Top}: the six attribute fields and ground-truth features. \textit{Bottom}: Our approaches and baselines, each shown as the attribute values and cluster labels along the ordering (left), and as each pixel's position in the ordering (right). Non-adjacent transitions are shown with white bars splitting the cluster label bar.}
    \label{fig:multivariate_example}
\end{figure}

Each field of $64 \times 64$ elements is generated by placing
quadrilaterals and ellipses of random shape and size, rendered in order of
decreasing size so that small shapes remain visible, and the connected
subregions formed by their overlaps constitute the feature regions
(\cref{fig:multivariate_example}). Every element of a feature receives the
same six-dimensional base vector, sampled with uniformly distributed
orientation and an independently sampled magnitude between 0.25 and 1. We
then add Gaussian noise of random intensity to every attribute dimension,
keeping the variation within a feature below the contrast between features
so that the ground-truth labels remain unambiguous. The features are thus
easy to separate by their attributes but hard to traverse, as the overlaps
produce irregular shapes and adjacencies. The evaluation therefore does not test whether the features can be separated, but how well each ordering keeps the features
contiguous and adjacent under the constraints of a linearization.

Feature coherence comprises two requirements: features should occupy
contiguous segments, and transitions between them should connect features
that are adjacent in the field. We quantify the first as the positional
displacement toward an optimally compact ordering. For a feature of size
$m$ with sorted positions $p_1 < \dots < p_m$ in the linearization, the
minimal total displacement needed to gather it into a contiguous block is
\begin{equation}
d=\sum_i \lvert q_i-\operatorname{median}(q)\rvert, \quad q_i=p_i-i ,
\end{equation}
which is zero exactly if the feature is contiguous. We report the \textit{average displacement} as $d/m$
averaged over all features and weighted by feature size. The second requirement is a validity
condition rather than a quality measure.
The \textit{invalid transitions} score counts transitions between non-adjacent features, normalized by the number of features. 

Every jump-free traversal satisfies it by construction, so the
score carries information for orderings that are free to leave
the grid. It also conditions the first measure, as displacement achieved by
placing non-adjacent features side by side is not comparable to
displacement achieved under the constraint. 
For FAL, neither score is guaranteed to be zero, as its guarantees concern the regions of the constrained hierarchy rather than the ground-truth features.

We compare our approaches against Hilbert as well as the data-driven and context-based SFCs, whose edge weights extend naturally to distances between attribute vectors~\cite{iteractive_sensitivity}. 
We re-implemented the 2D version using the Euclidean distance. We additionally include OLO in two variants. 
The constrained variant (OLO-C) builds its hierarchy on the neighborhood graph as in our construction but orders it post hoc, and thus serves as an ablation of the chain constraint. 
The unconstrained variant builds on regular Ward clustering and tests whether discarding the adjacency constraint is in fact beneficial, or merely yields an ordering that scores favorably on attribute coherence while being invalid at the feature level. 
Both receive the same blended features as our construction ($\alpha=0.2$), and we use the SciPy~\cite{SciPy} implementation. The merge-tree linearization is omitted, as it does not extend to multivariate data and targets a different notion of feature: connected components of super- and sublevel sets, ranked by persistence. 
The supplemental material reports the scalar-field comparison, in which it keeps topological structures intact while interleaving spatially disconnected ones.

\begin{figure}[htb!]
    \centering
    \includegraphics[width=1\linewidth]{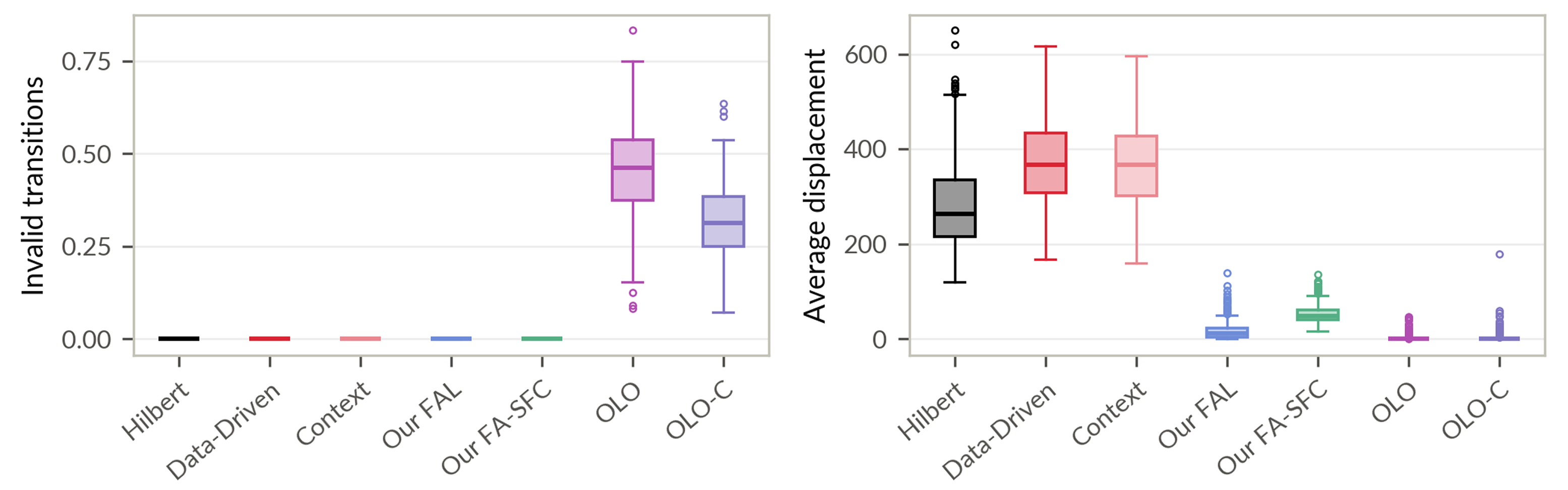}
    \caption{Boxplots of the two feature coherence measures, \textit{invalid transitions} and \textit{average displacement}.}
    \label{fig:multivariate_results}
\end{figure}

\begin{figure*}[htb!]
    \centering
    \includegraphics[width=1\linewidth]{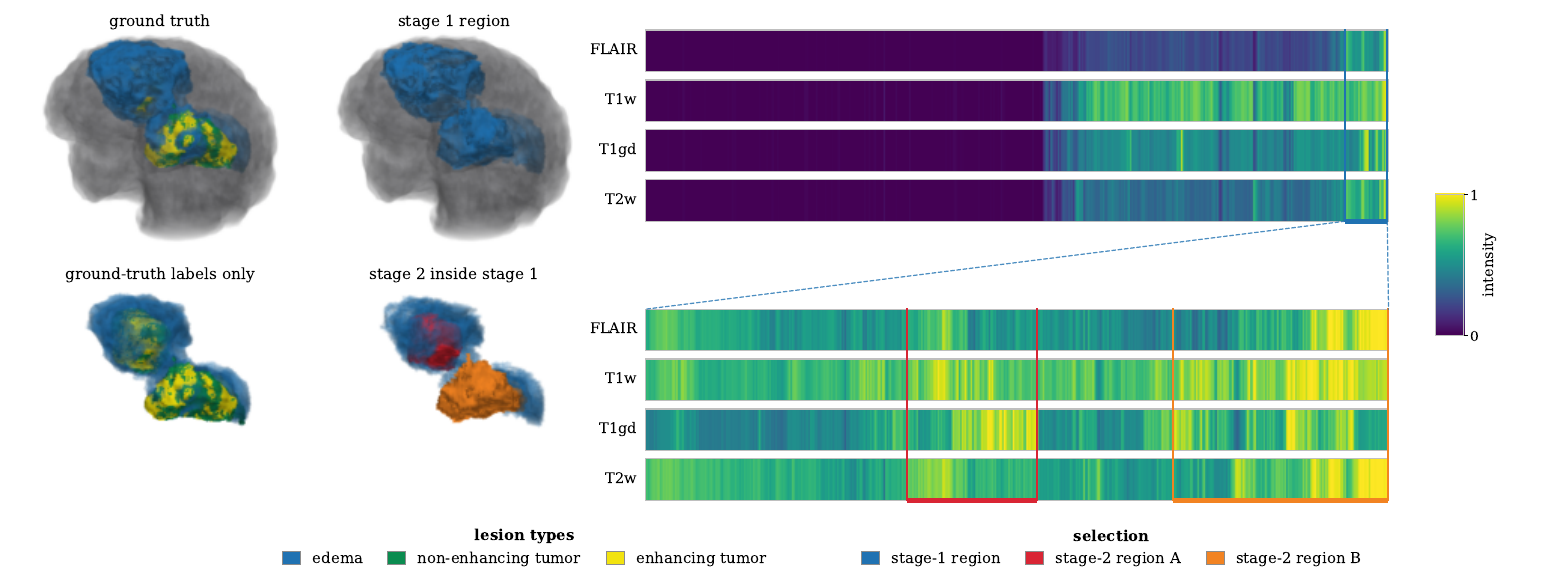}
    \caption{A multivariate brain scan showing an edema with two disconnected tumor regions inside. On the right side, an FA-SFC is used for a two-stage selection of these regions. The left side shows volume renderings of ground-truth labels and the selected regions.}
    \label{fig:volume_example_brain}
\end{figure*}

\subsection{Results}
\Cref{fig:multivariate_results} reports the results over $500$ random
samples. Neither FAL nor FA-SFC produces a single transition between
non-adjacent features on any tested sample. Both OLO variants, in
contrast, introduce at least one such transition in every sample, with a
median of just under one half of all transitions for OLO and just under one
third for OLO-C. This is thus a systematic property of the post-hoc
ordering step: even on a connectivity-constrained hierarchy, ordering by
attribute distance invents adjacency that the chain constraint excludes,
confirming the argument of \cref{sec:method}. 
In \cref{fig:multivariate_example}, for instance, both OLO variants place the light blue feature next to the light green one, which lies on the opposite side of the field.

FAL and FA-SFC reach median displacements of about 10 and 50, against more
than 250 for the data-driven and Hilbert curves. OLO and OLO-C reach zero
in most samples, but only by exploiting the invented transitions, so the
two are not on the same scale. 
Our displacement is partly by design: a feature enclosed by another can be reached only by interrupting the enclosing one, which the constrained clustering therefore splits (\cref{fig:split-enclosed}), unless the traversal starts or ends inside it.
Displacement also arises where a feature is largely but not fully enclosed, as for the light red feature inside the light orange one, where OLO is affected in the same way. 
The higher displacement of FA-SFC stems from its superblocks: at feature borders, mixed superblocks assign individual elements to a neighboring feature.

This also illustrates why feature coherence complements the established
coherence trade-off rather than duplicating it. 
Considered in isolation, the trade-off favors OLO for $\beta < 0.42$, FAL for
$\beta \in [0.42, 0.89]$, and Hilbert for $\beta > 0.89$, which would
suggest that OLO is preferable whenever attribute coherence is weighted
more heavily. 
Its advantage in that regime, however, rests on the invented transitions and thus reflects a violated adjacency constraint rather than a better linearization. 
The established measures capture this only faintly: these transitions reduce spatial coherence by only about $0.16$.
Detailed results are provided in the supplemental material.

\subsection{Case Study: Multimodal Brain Scan}
\label{sec:brain}
To illustrate our approach in a multi-field volume visualization context,
\cref{fig:volume_example_brain} shows how our FA-SFC exposes the tumor
region of a multimodal brain scan from the Medical Segmentation
Decathlon~\cite{MSD}. The scan comprises four modalities, FLAIR, T1w,
T1gd, and T2w, and three label types, edema, non-enhancing tumor, and
enhancing tumor, which are detectable only from a combination of the
modalities. It contains a single connected edema region enclosing two
tumor regions. Across all four modalities, the background is near zero,
brain tissue is higher, and the edema and tumor are highest. The figure
marks the edema region in blue at a first-level selection and resolves it
further below, where two subregions, marked in red and orange, correspond
to the two disconnected tumor regions, each interleaving
non-enhancing and enhancing tumor tissue.

\section{Runtime}
\label{sec:runtime}
\label{sec:runtime_eval}
We implemented both methods in C++. Since the agglomerative clustering
dominates the runtime, we based this step on the efficient implementation of
Higra~\cite{higra}. On grids, constrained agglomerative clustering typically runs in $O(n \log n)$. 
Chained bisection repeats it once per level of the hierarchy, whose depth lies between $\log n$ for balanced and $n$ for maximally unbalanced splits. 
In practice, the position term (\cref{sec:feature_blend}) favors balanced splits in homogeneous regions, and caching the hierarchy avoids many recomputations.
OLO, in contrast, grows cubically in its optimal leaf ordering step, which makes it impractical for larger fields.

A runtime experiment on synthetic 2D fields in the supplemental material is
consistent with this. FAL is only moderately slower than a single
agglomerative clustering with Higra: up to $512\times512$, both take about
two seconds, and at $2048\times2048$ the clustering takes 47 seconds, FAL
74 seconds with cached hierarchy, and 113 seconds without. FA-SFC clusters at
superblock resolution and is about four times faster than FAL (18 seconds at
$2048\times2048$), which can be attributed to the downsampling by a factor of four. OLO, using the SciPy implementation~\cite{SciPy}, already
takes 332 seconds at $64\times64$. On the $120{\times}148{\times}122$ brain
scan, FAL takes 31 seconds and FA-SFC 2.7 seconds. In theory, data-driven
SFCs should be comparable or faster, since their dominant step is a minimum
spanning tree of the same complexity on static edge weights. The original
MATLAB implementation nevertheless takes 111 seconds at $256\times256$, which
we attribute to the implementation rather than the method. The merge-tree
linearization is faster than FAL at large sizes (26 seconds at
$2048\times2048$).

\section{Discussion}
\label{sec:discussion}
We presented a feature-aware approach to the linearization of scalar and multivariate fields.
Rather than assembling an ordering through a fixed pattern or greedy local merges, our method bisects the data hierarchically top-down, so that the ordering follows the regions of the hierarchy by construction.
At full resolution, no jump-free linearization can keep a bridged region contiguous, and the two variants resolve this in complementary ways: FAL keeps every region contiguous at full resolution but contains jumps, whereas FA-SFC is jump-free (with respect to 8- and 26-connectivity) but resolves features at superblock granularity and loops through branches.

The more consequential result is the one the established axes do not express.
Attribute and spatial coherence are aggregate, local statistics: a linearization can score well on both while systematically placing disconnected regions side by side, misleading anyone who reads adjacency off it in a way no score reveals.
Both OLO variants do exactly this, whereas our constructions produce no such transition on any tested sample.
We argue for feature coherence as a third, structural axis, to be reported whenever a linearization is meant to be read as a map of the domain rather than as a sorted value sequence.
Its role is not to replace the established measures but to make them interpretable.
Since it is computed against regions defined independently of our hierarchy, it also penalizes our orderings wherever the clustering misses a boundary.

\subsection*{Limitations and Future Work}
Feature recovery inherits the assumptions of the clustering: where features overlap in attribute space, as may occur in ensemble or spatio-temporal data, the clustering may fail to separate them, and the ordering can only keep contiguous the regions it resolves.
Since chained bisection requires only a partition into two connected regions that respects the chain constraint, other procedures can replace agglomerative clustering.
For ensembles, a single shared ordering is obtained by treating the member values as attribute vectors, but features that shift between members then fragment into their intersections, so a clustering that accounts for such shifts is particularly worthwhile.

FAL may interrupt thin or strongly branched features at its jumps, whose length is not bounded, whereas FA-SFC cannot resolve features finer than its superblocks and orders branches by a cycle construction that ignores the hierarchy.
Superblocks that adapt their size to feature boundaries, and a feature-aware loop construction for branches, could combine the strengths of both variants.
Our experiments are limited to regular grids; FAL already applies to any connected neighborhood graph, but evaluating it on unstructured meshes or particle data, and extending FA-SFC to them, remains future work.

Both feature coherence measures require known feature regions, so they apply to synthetic fields and to labeled data where labels are purely attribute-based.
Without ground truth, the established axes remain the practical choice and are informative as long as the structural properties of the compared constructions are known and comparable.
A measure that operates without ground truth would close the remaining gap.

Finally, the detail our linearizations convey is bounded, as for any linearization, by the number of elements distinguishable within a single strip.
Our construction offers an unexploited resource for aggregated representations: a full clustering hierarchy, aligned with the ordering and connected at every level, along which an overview can aggregate coherent features and resolve them on demand.
Stacked spatio-temporal and ensemble visualizations~\cite{motion_rug, temporal_merge_tree} are the most direct setting in which to demonstrate this value.

\section{Conclusion}
Our results show that spatial adjacency can be treated as a hard constraint rather than a cost while still gaining coherence: compared with data-driven SFCs, both variants improve attribute and spatial coherence simultaneously, and when both objectives matter comparably, FAL outperforms all compared methods.
Chained bisection keeps every region of a connected hierarchy contiguous by construction, which FAL preserves at full resolution and FA-SFC outside of branches, and neither variant placed non-adjacent features side by side in any tested sample.
Both OLO variants reach higher attribute coherence but invent such transitions in every sample, OLO-C even on a connectivity-constrained hierarchy, so post-hoc ordering does not prevent them. 
For designers of linearization-based visualizations, two consequences follow.
Whenever a linearization is read as a map of the domain, feature coherence should be reported alongside attribute and spatial coherence, which reflect invented adjacency only faintly. 
Stacked displays built on data-driven SFCs, such as the sensitivity analysis of Evers et al. \cite{iteractive_sensitivity}, can adopt our orderings directly, FA-SFC where continuity matters and FAL where detail does. 
Extending this to stacked displays whose features shift between time steps or members is the natural next step.

\noindent\newline
\textbf{Acknowledgments.}
Funded by the Deutsche Forschungsgemeinschaft (DFG, German Research Foundation) -- 545837520.

\FloatBarrier
\newpage
\bibliographystyle{plain}
\bibliography{template}

\appendix
\clearpage

\section*{Supplemental Materials}
\label{sec:supplemental_materials}

This supplemental material provides pseudocode for the main loop of our chained bisection, extended versions of the figures in the main text, the per-dataset plots that were aggregated there, and tables with the exact numbers behind the evaluations.

\section{Chained Bisection Algorithm}
\Cref{alg:chained_bisection} summarizes our chained bisection. It relies on
four subroutines. \textsc{BorderNodes}$(R_i, R_j)$ returns the nodes of
$R_i$ adjacent to $R_j$, or all of $R_i$ if $R_j$ does not exist, as for the
first and last region of the traversal.
\textsc{ConstrainedBisect}$(R_i, A_\mathrm{entry}, A_\mathrm{exit})$ returns
the two clusters produced by connectivity-constrained agglomerative
clustering of $R_i$.
\textsc{Orient}$(C, C', A_\mathrm{entry}, A_\mathrm{exit})$ orders the two
clusters such that the first contains an entry anchor and the second an
exit anchor. \textsc{Components}$(R)$ returns the connected components of
$R$ in $G$.

\begin{algorithm}[hb]
\caption{Chained bisection.}
\label{alg:chained_bisection}
\begin{algorithmic}[1]
\Require connected graph $G=(V,E)$, attributes $f:V\to\mathbb{R}^d$
\Ensure traversal sequence $S$ over singleton regions

\Function{ChainedBisection}{}
    \State $P \gets \{R_0\}$ with $R_0 = V$; \quad $S \gets (0)$
    \While{$\exists R \in P: |R| > 1$}
    \Statex \Comment{invariant: every non-singleton region occurs exactly once in $S$}
        \State $R_i \gets \arg\max_{R \in P} |R|$
               \Comment{unique index $i$ in $S$}
        \State $A_\mathrm{entry} \gets \textsc{BorderNodes}(R_i, R_{i-1})$
        \State $A_\mathrm{exit\phantom{y}} \gets \textsc{BorderNodes}(R_i, R_{i+1})$
        \If{$A_\mathrm{entry} = A_\mathrm{exit}$ \textbf{and} $|A_\mathrm{entry}| = 1$}
            \Comment{bridge}
            \State $R_{i'} \gets A_\mathrm{exit}$
            \State $(C_1, \dots, C_m) \gets \textsc{Components}(R_i \setminus R_{i'})$
            \State replace $i$ in $S$ by $(i', C_1, i', \dots, C_m, i')$
            \State replace $R_i$ in $P$ with $R_{i'}, C_1, \dots, C_m$
        \Else
            \State $(C, C') \gets
                   \textsc{ConstrainedBisect}(R_i, A_\mathrm{entry}, A_\mathrm{exit})$
            \State $(R_{i'}, R_{i''}) \gets
                   \textsc{Orient}(C, C', A_\mathrm{entry}, A_\mathrm{exit})$
            \State replace $i$ in $S$ by $(i', i'')$
            \State replace $R_i$ in $P$ with $R_{i'}$ and $R_{i''}$
        \EndIf
    \EndWhile
    \State \Return $S$
\EndFunction
\end{algorithmic}
\end{algorithm}

\section{Tests and Verification}
The published code includes the following checks.

\textbf{Local traversal patterns.} A test exhaustively verifies all main-track configurations (12 in 2D, 30 in 3D) and crossing-point configurations (36 in 2D, 450 in 3D): each local ordering visits every node of its superblock exactly once, begins on the ingoing and ends on the outgoing face, and connects only 8-neighbors (26 in 3D). 
A further test verifies that the patterns of neighboring superblocks connect without jumps.

\textbf{Runtime assertions.} An optional debug mode asserts at every step of chained bisection that the adjacency constraint holds and that both subregions are connected, including the components created by bridging steps. 
It is disabled by default, as it increases the runtime.

\textbf{Implementation parity.} A test verifies that our Python and C++ implementations produce identical linearizations.

\section{Parameter Study}
\label{sec:eval_alpha}

\begin{figure}[htb!]
  \centering
  \includegraphics[width=0.85\linewidth]{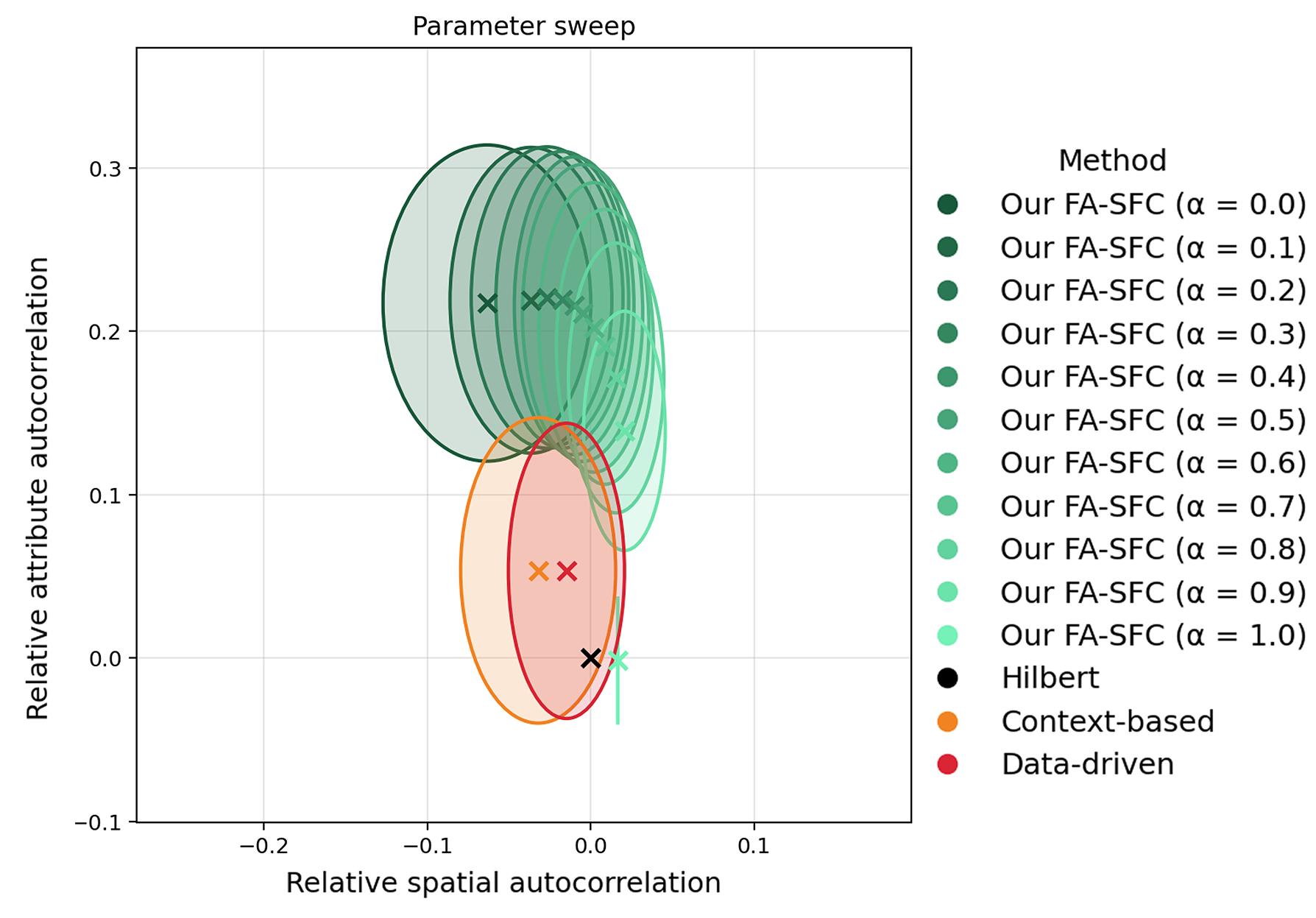}
  \caption{Effect of the weighting parameter $\alpha$ of the feature-aware
  space-filling curve on the Tiny ImageNet dataset~\cite{tinyImageNet},
  visualized in a coherence scatter plot. Green markers show the results
  for increasing $\alpha$; the remaining markers show the compared
  methods.}
  \label{fig:parameter_sweep}
\end{figure}

We examine how the blending parameter $\alpha$, which balances attribute
and spatial distance in the clustering cost
(\cref{sec:feature_blend} of the main paper), influences our feature-aware
space-filling curves.
\Cref{fig:parameter_sweep} shows the coherence scatter plot for the Tiny
ImageNet dataset~\cite{tinyImageNet}.
The configurations follow a Pareto trade-off curve, attaining a higher mean
attribute autocorrelation than both the context-based and the data-driven
space-filling curves for most values, while the spatial autocorrelation is
slightly lower for $\alpha < 0.4$ and exceeds theirs for larger values.
Consistent with this, the ordering gradually approaches a Hilbert-like
structure as $\alpha$ increases.
The parameter is not intended as a tuning target: its purpose is to
stabilize the linearization where attribute differences alone leave the
ordering underdetermined, in particular in homogeneous regions, so small
values are the intended operating regime.
We use $\alpha = 0.2$ for all datasets and experiments, without per-dataset tuning.

\section{Extended Runtime Evaluation}
Our construction is intended as a precomputation: the ordering is computed
once and then reused by the visualization. This section therefore
establishes how the runtime scales with the field size and how it compares
to the baselines, rather than claiming interactive performance.
 
We generate synthetic 2D scalar fields with the same generator as the
multivariate fields of the main paper (\cref{sec:multivariate}), but assign
each feature a single scalar value instead of a six-dimensional vector,
again with added Gaussian noise. The side length ranges from $4$ to $2048$,
that is, from $16$ to about $4.2$ million elements. All methods operate on
the same prebuilt grid graphs and attributes, and we measure the algorithm
only, excluding graph construction and input/output, as mean and standard
deviation over eight runs on an Intel Core Ultra 9 285K with 64\,GB of RAM.
FAL and FA-SFC are implemented in C++ with data structures and runtime
optimizations inspired by Higra~\cite{higra}. The single agglomerative
clustering with Ward linkage is computed directly with the Higra library;
it is not a linearization but serves as a reference for the cost of one
hierarchy on the full field. "FAL (no hierarchy)" denotes FAL without the
hierarchy caching of \cref{sec:bisection}. The merge-tree linearization is
our Python re-implementation, for the data-driven SFCs we use the original
MATLAB implementation~\cite{data_driven}, and for OLO the SciPy
implementation~\cite{SciPy}, including the computation of the linkage. We
stopped OLO after $64 \times 64$ and the data-driven SFCs after
$256 \times 256$, as their runtime grew prohibitively.

\begin{figure}[htb!]
  \centering
  \includegraphics[width=\linewidth]{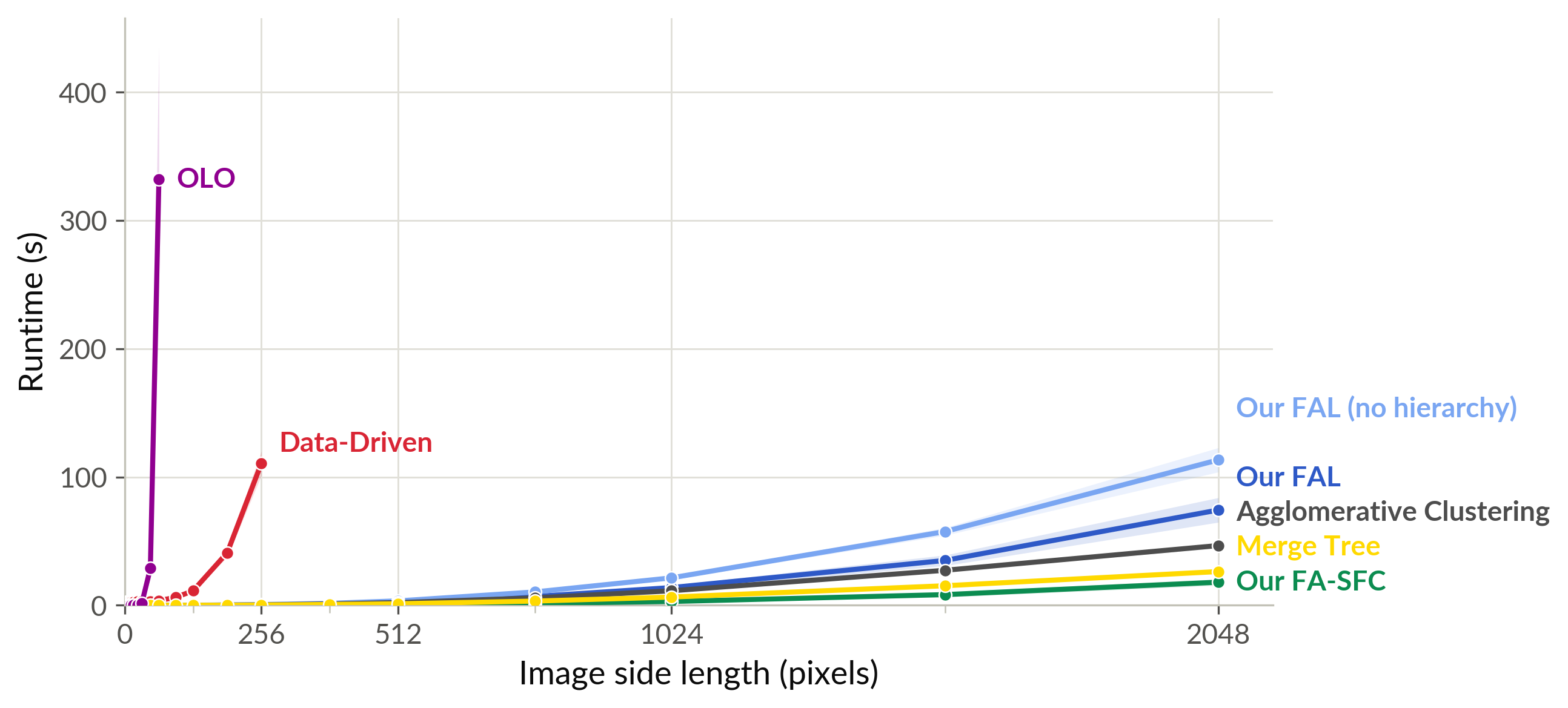}
  \caption{Runtime of all methods on synthetic 2D scalar fields of
  increasing side length, as mean over eight runs with the standard
  deviation as shaded band. OLO and the data-driven SFCs end at the
  largest size at which they were run. \Cref{tab:runtime} lists the exact
  values.}
  \label{fig:runtime_all}
\end{figure}

\begin{figure}[htb!]
  \centering
  \includegraphics[width=\linewidth]{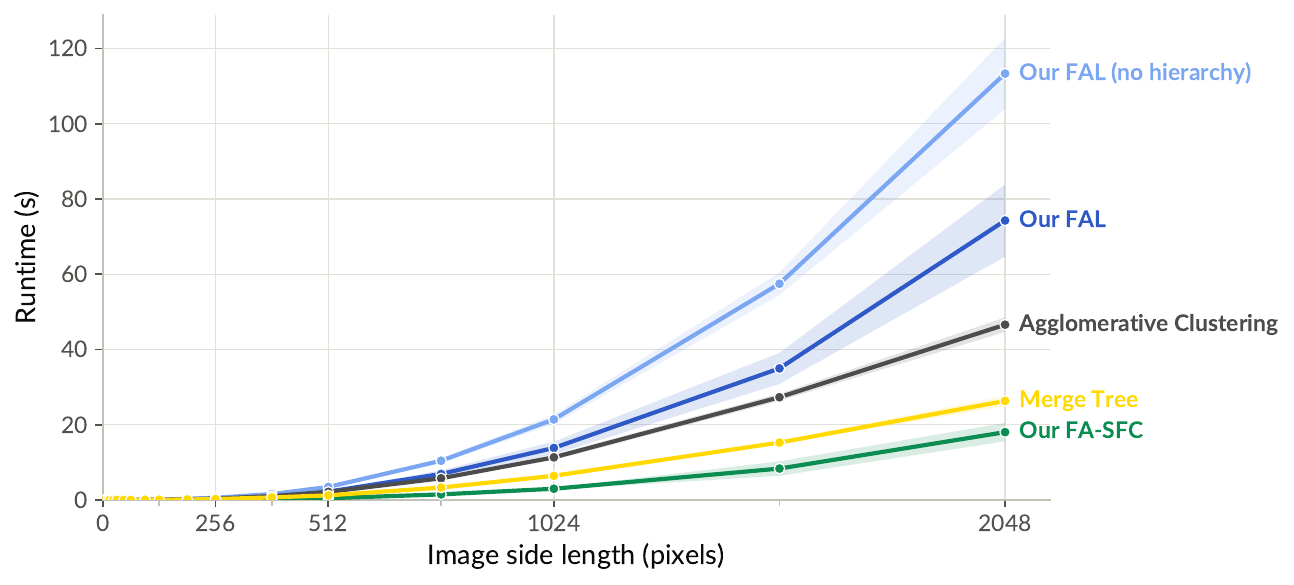}
  \caption{Detailed Results for FAL, FA-SFC and Merge-Tree. \Cref{tab:runtime} lists the exact
  values.}
  \label{fig:runtime_scaling}
\end{figure}

The results for all methods are shown in \cref{fig:runtime_all} and \cref{fig:runtime_scaling}, the runtimes are also listed as numbers in \cref{tab:runtime}.
 
\begin{table*}[t]
\centering
\caption{Runtime in seconds (mean $\pm$ standard deviation over eight runs)
on synthetic 2D scalar fields, measuring the algorithm only on prebuilt
graphs and attributes. FAL, FA-SFC, and the single Ward
clustering are implemented in C++, the data-driven SFCs in the original
MATLAB code, the merge tree implementation in python, and OLO with SciPy. --: not run at this size. Fastest method per size in bold.}
\label{tab:runtime}
\resizebox{\linewidth}{!}{%
\begin{tabular}{rrrrrrrr}
\toprule
Size & Our FA-SFC & Our FAL & Our FAL (no hierarchy) & Agglomerative Clustering & Data-Driven & Merge Tree & OLO \\
\midrule
$4\times4$ & $8.9{\times}10^{-5}$\,{\scriptsize $\pm 1.0{\times}10^{-5}$} & $\mathbf{5.6{\times}10^{-5}}$\,{\scriptsize $\pm 8.9{\times}10^{-6}$} & $6.8{\times}10^{-5}$\,{\scriptsize $\pm 8.3{\times}10^{-6}$} & $1.2{\times}10^{-4}$\,{\scriptsize $\pm 1.2{\times}10^{-5}$} & $2.53$\,{\scriptsize $\pm 0.163$} & $9.9{\times}10^{-5}$\,{\scriptsize $\pm 8.2{\times}10^{-6}$} & $8.0{\times}10^{-4}$\,{\scriptsize $\pm 3.2{\times}10^{-5}$} \\
$6\times6$ & $1.2{\times}10^{-4}$\,{\scriptsize $\pm 1.3{\times}10^{-5}$} & $\mathbf{8.6{\times}10^{-5}}$\,{\scriptsize $\pm 7.5{\times}10^{-6}$} & $1.1{\times}10^{-4}$\,{\scriptsize $\pm 7.1{\times}10^{-6}$} & $4.6{\times}10^{-4}$\,{\scriptsize $\pm 8.4{\times}10^{-4}$} & $2.64$\,{\scriptsize $\pm 0.120$} & $1.5{\times}10^{-4}$\,{\scriptsize $\pm 1.1{\times}10^{-5}$} & $1.3{\times}10^{-3}$\,{\scriptsize $\pm 1.1{\times}10^{-3}$} \\
$8\times8$ & $1.3{\times}10^{-4}$\,{\scriptsize $\pm 1.9{\times}10^{-5}$} & $\mathbf{1.3{\times}10^{-4}}$\,{\scriptsize $\pm 1.5{\times}10^{-5}$} & $1.8{\times}10^{-4}$\,{\scriptsize $\pm 1.3{\times}10^{-5}$} & $1.9{\times}10^{-4}$\,{\scriptsize $\pm 3.9{\times}10^{-5}$} & $2.60$\,{\scriptsize $\pm 0.089$} & $2.1{\times}10^{-4}$\,{\scriptsize $\pm 1.2{\times}10^{-5}$} & $1.7{\times}10^{-3}$\,{\scriptsize $\pm 1.5{\times}10^{-3}$} \\
$12\times12$ & $\mathbf{2.0{\times}10^{-4}}$\,{\scriptsize $\pm 1.8{\times}10^{-5}$} & $2.4{\times}10^{-4}$\,{\scriptsize $\pm 1.6{\times}10^{-5}$} & $4.0{\times}10^{-4}$\,{\scriptsize $\pm 2.4{\times}10^{-5}$} & $5.6{\times}10^{-4}$\,{\scriptsize $\pm 7.2{\times}10^{-4}$} & $2.69$\,{\scriptsize $\pm 0.147$} & $1.1{\times}10^{-3}$\,{\scriptsize $\pm 2.0{\times}10^{-3}$} & $3.1{\times}10^{-3}$\,{\scriptsize $\pm 2.8{\times}10^{-4}$} \\
$16\times16$ & $7.5{\times}10^{-4}$\,{\scriptsize $\pm 1.4{\times}10^{-3}$} & $\mathbf{4.4{\times}10^{-4}}$\,{\scriptsize $\pm 4.7{\times}10^{-5}$} & $1.2{\times}10^{-3}$\,{\scriptsize $\pm 1.4{\times}10^{-3}$} & $4.4{\times}10^{-4}$\,{\scriptsize $\pm 1.4{\times}10^{-5}$} & $2.65$\,{\scriptsize $\pm 0.131$} & $6.6{\times}10^{-4}$\,{\scriptsize $\pm 1.9{\times}10^{-5}$} & $0.020$\,{\scriptsize $\pm 6.4{\times}10^{-3}$} \\
$24\times24$ & $\mathbf{4.5{\times}10^{-4}}$\,{\scriptsize $\pm 4.3{\times}10^{-5}$} & $1.4{\times}10^{-3}$\,{\scriptsize $\pm 1.5{\times}10^{-3}$} & $1.6{\times}10^{-3}$\,{\scriptsize $\pm 6.2{\times}10^{-5}$} & $8.7{\times}10^{-4}$\,{\scriptsize $\pm 2.7{\times}10^{-5}$} & $2.96$\,{\scriptsize $\pm 0.187$} & $2.0{\times}10^{-3}$\,{\scriptsize $\pm 1.1{\times}10^{-3}$} & $0.263$\,{\scriptsize $\pm 0.095$} \\
$32\times32$ & $\mathbf{7.0{\times}10^{-4}}$\,{\scriptsize $\pm 9.3{\times}10^{-5}$} & $2.2{\times}10^{-3}$\,{\scriptsize $\pm 1.6{\times}10^{-3}$} & $3.5{\times}10^{-3}$\,{\scriptsize $\pm 1.0{\times}10^{-3}$} & $1.9{\times}10^{-3}$\,{\scriptsize $\pm 1.0{\times}10^{-3}$} & $2.83$\,{\scriptsize $\pm 0.150$} & $2.7{\times}10^{-3}$\,{\scriptsize $\pm 4.8{\times}10^{-5}$} & $1.65$\,{\scriptsize $\pm 0.444$} \\
$48\times48$ & $\mathbf{1.4{\times}10^{-3}}$\,{\scriptsize $\pm 1.3{\times}10^{-4}$} & $8.6{\times}10^{-3}$\,{\scriptsize $\pm 3.3{\times}10^{-3}$} & $0.011$\,{\scriptsize $\pm 4.7{\times}10^{-3}$} & $5.1{\times}10^{-3}$\,{\scriptsize $\pm 1.5{\times}10^{-3}$} & $2.93$\,{\scriptsize $\pm 0.113$} & $7.9{\times}10^{-3}$\,{\scriptsize $\pm 2.9{\times}10^{-3}$} & $28.8$\,{\scriptsize $\pm 8.04$} \\
$64\times64$ & $\mathbf{3.5{\times}10^{-3}}$\,{\scriptsize $\pm 1.3{\times}10^{-3}$} & $0.017$\,{\scriptsize $\pm 9.2{\times}10^{-3}$} & $0.022$\,{\scriptsize $\pm 0.011$} & $0.011$\,{\scriptsize $\pm 5.9{\times}10^{-3}$} & $3.67$\,{\scriptsize $\pm 0.197$} & $0.017$\,{\scriptsize $\pm 7.4{\times}10^{-3}$} & $332$\,{\scriptsize $\pm 104$} \\
$96\times96$ & $\mathbf{7.2{\times}10^{-3}}$\,{\scriptsize $\pm 1.0{\times}10^{-3}$} & $0.023$\,{\scriptsize $\pm 3.5{\times}10^{-3}$} & $0.044$\,{\scriptsize $\pm 7.5{\times}10^{-3}$} & $0.015$\,{\scriptsize $\pm 5.0{\times}10^{-4}$} & $6.26$\,{\scriptsize $\pm 0.368$} & $0.032$\,{\scriptsize $\pm 0.011$} & -- \\
$128\times128$ & $\mathbf{0.021}$\,{\scriptsize $\pm 0.014$} & $0.063$\,{\scriptsize $\pm 0.037$} & $0.108$\,{\scriptsize $\pm 0.057$} & $0.052$\,{\scriptsize $\pm 0.051$} & $11.3$\,{\scriptsize $\pm 0.614$} & $0.066$\,{\scriptsize $\pm 0.026$} & -- \\
$192\times192$ & $\mathbf{0.032}$\,{\scriptsize $\pm 4.1{\times}10^{-3}$} & $0.198$\,{\scriptsize $\pm 0.117$} & $0.323$\,{\scriptsize $\pm 0.152$} & $0.186$\,{\scriptsize $\pm 0.114$} & $41.0$\,{\scriptsize $\pm 3.37$} & $0.134$\,{\scriptsize $\pm 7.3{\times}10^{-3}$} & -- \\
$256\times256$ & $\mathbf{0.068}$\,{\scriptsize $\pm 7.2{\times}10^{-3}$} & $0.326$\,{\scriptsize $\pm 0.026$} & $0.591$\,{\scriptsize $\pm 0.096$} & $0.349$\,{\scriptsize $\pm 7.9{\times}10^{-3}$} & $111$\,{\scriptsize $\pm 9.53$} & $0.245$\,{\scriptsize $\pm 3.8{\times}10^{-3}$} & -- \\
$384\times384$ & $\mathbf{0.215}$\,{\scriptsize $\pm 0.033$} & $1.04$\,{\scriptsize $\pm 0.086$} & $1.57$\,{\scriptsize $\pm 0.070$} & $1.04$\,{\scriptsize $\pm 0.072$} & -- & $0.685$\,{\scriptsize $\pm 0.169$} & -- \\
$512\times512$ & $\mathbf{0.465}$\,{\scriptsize $\pm 0.074$} & $2.22$\,{\scriptsize $\pm 0.273$} & $3.47$\,{\scriptsize $\pm 0.379$} & $2.15$\,{\scriptsize $\pm 0.101$} & -- & $1.22$\,{\scriptsize $\pm 0.043$} & -- \\
$768\times768$ & $\mathbf{1.48}$\,{\scriptsize $\pm 0.290$} & $6.91$\,{\scriptsize $\pm 0.973$} & $10.4$\,{\scriptsize $\pm 0.646$} & $5.76$\,{\scriptsize $\pm 0.305$} & -- & $3.30$\,{\scriptsize $\pm 0.152$} & -- \\
$1024\times1024$ & $\mathbf{2.98}$\,{\scriptsize $\pm 0.259$} & $13.8$\,{\scriptsize $\pm 1.68$} & $21.4$\,{\scriptsize $\pm 1.24$} & $11.3$\,{\scriptsize $\pm 0.668$} & -- & $6.43$\,{\scriptsize $\pm 0.344$} & -- \\
$1536\times1536$ & $\mathbf{8.35}$\,{\scriptsize $\pm 1.92$} & $35.0$\,{\scriptsize $\pm 4.13$} & $57.5$\,{\scriptsize $\pm 2.99$} & $27.3$\,{\scriptsize $\pm 0.960$} & -- & $15.3$\,{\scriptsize $\pm 0.402$} & -- \\
$2048\times2048$ & $\mathbf{18.0}$\,{\scriptsize $\pm 2.46$} & $74.3$\,{\scriptsize $\pm 9.58$} & $113$\,{\scriptsize $\pm 9.44$} & $46.6$\,{\scriptsize $\pm 1.93$} & -- & $26.3$\,{\scriptsize $\pm 1.33$} & -- \\
\bottomrule
\end{tabular}}
\end{table*}

\section{Extended Qualitative Comparison}
\begin{figure*}[htbp]
    \centering
    \includegraphics[width=1\linewidth]{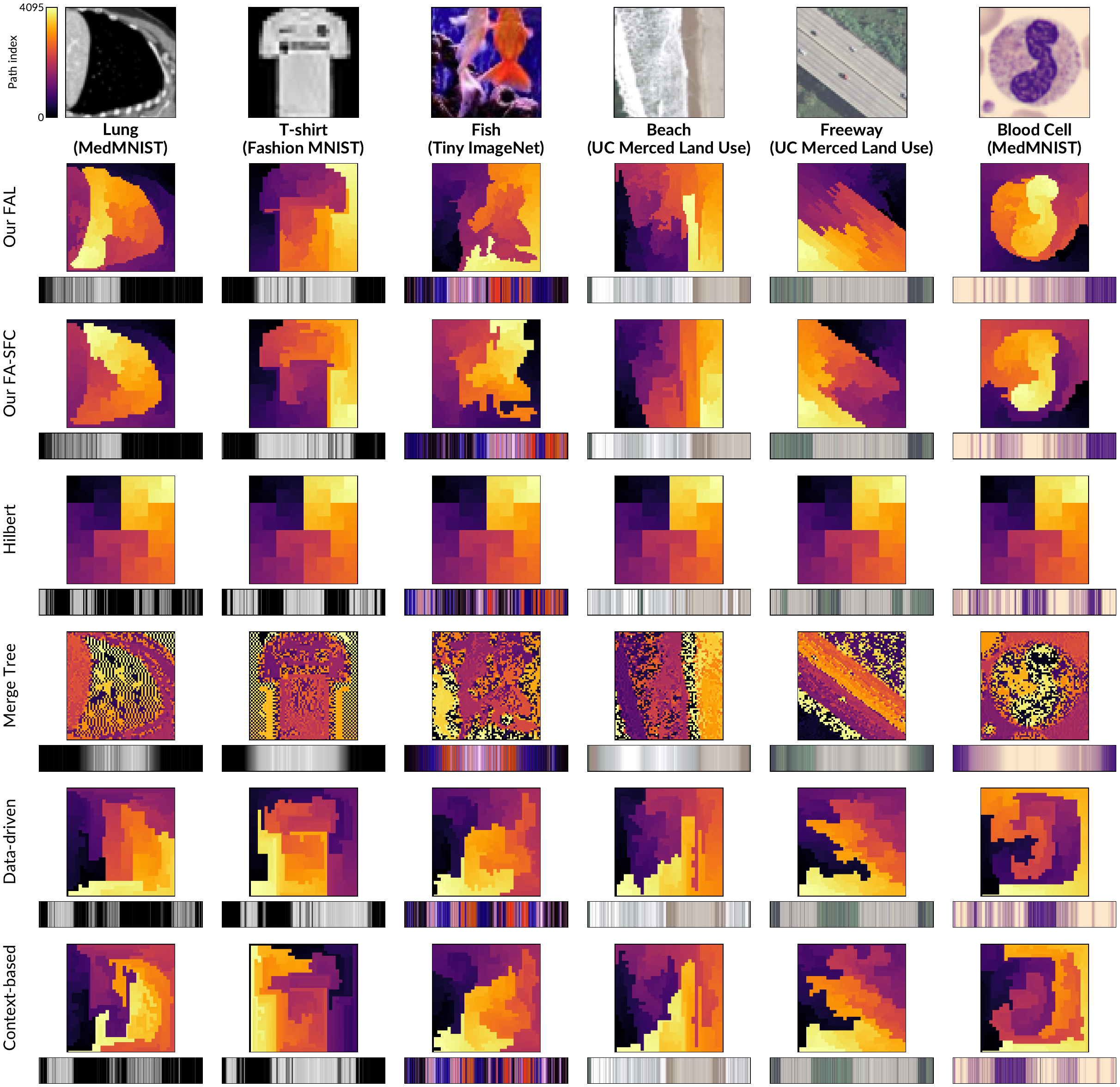}
    \caption{Qualitative comparison on one example per evaluation dataset (extended version). Color encodes each pixel's position in the 1D ordering (inferno, dark = start, light = end): uniform color means a region is visited contiguously, while abrupt changes mean it is fragmented across the ordering. Below each map, the linearization itself is shown as a strip of the data values in ordering sequence, where coherent features appear as contiguous blocks.}
    \label{fig:linearization_examples_full}
\end{figure*}

\Cref{fig:linearization_examples_full} extends the qualitative comparison of the main text. It adds our feature-aware linearizations alongside our feature-aware SFCs, which resolve the images in more detail, and the context-based curves alongside the data-driven ones, that is, the same construction without the locality term. The two curve variants differ only marginally, in line with the measured results, and each approach shows the characteristic behavior discussed in the main text.

\section{Per-Dataset Trade-off, Autocorrelation Plots and significance tests}
\begin{figure}[htb!]
    \centering
    \includegraphics[width=1\linewidth]{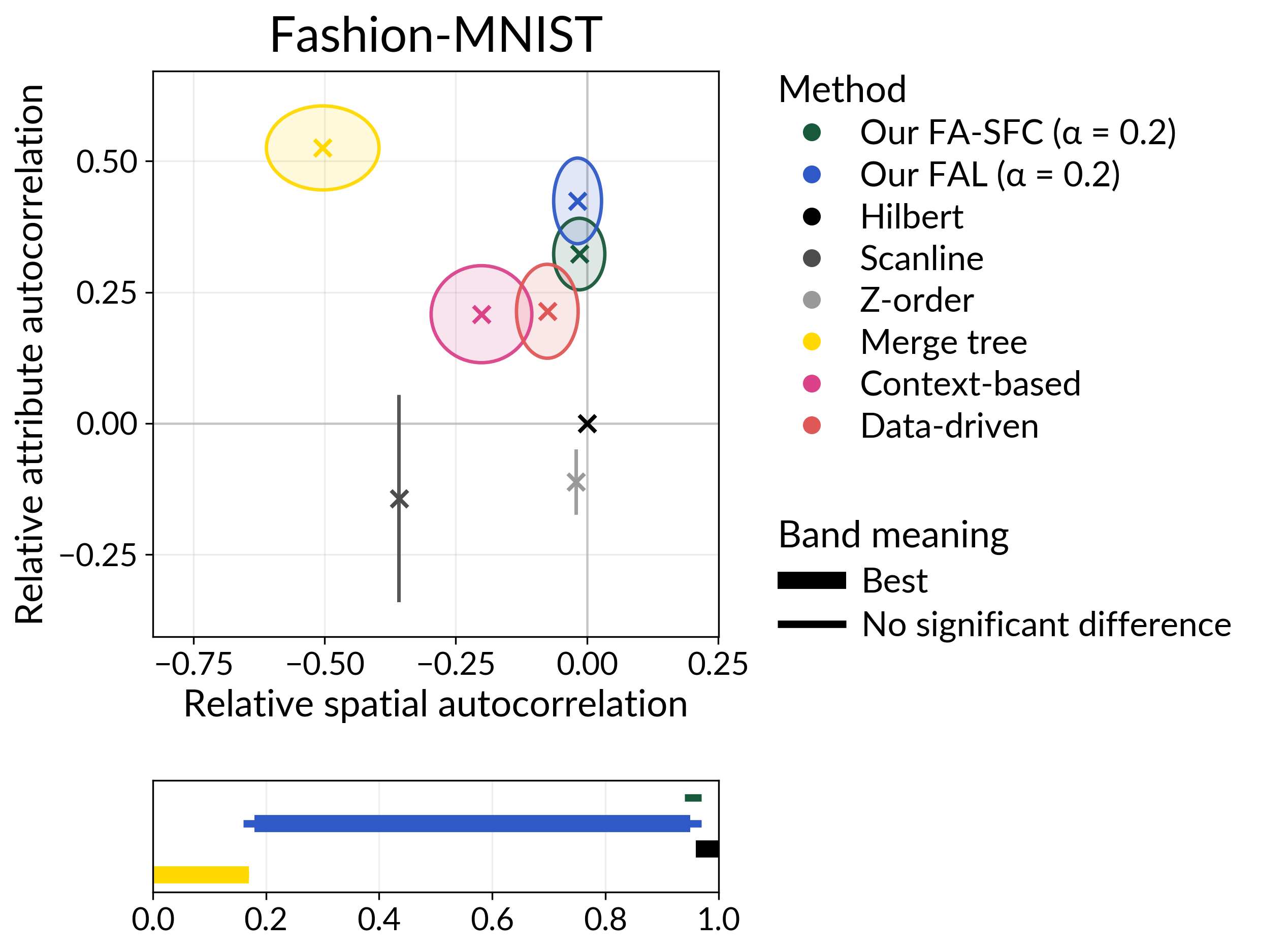}
    \caption{Trade-off plots for the Fashion-MNIST dataset.}
    \label{fig:results_fashion_mnist}
\end{figure}

\begin{figure}[htb!]
    \centering
    \includegraphics[width=1\linewidth]{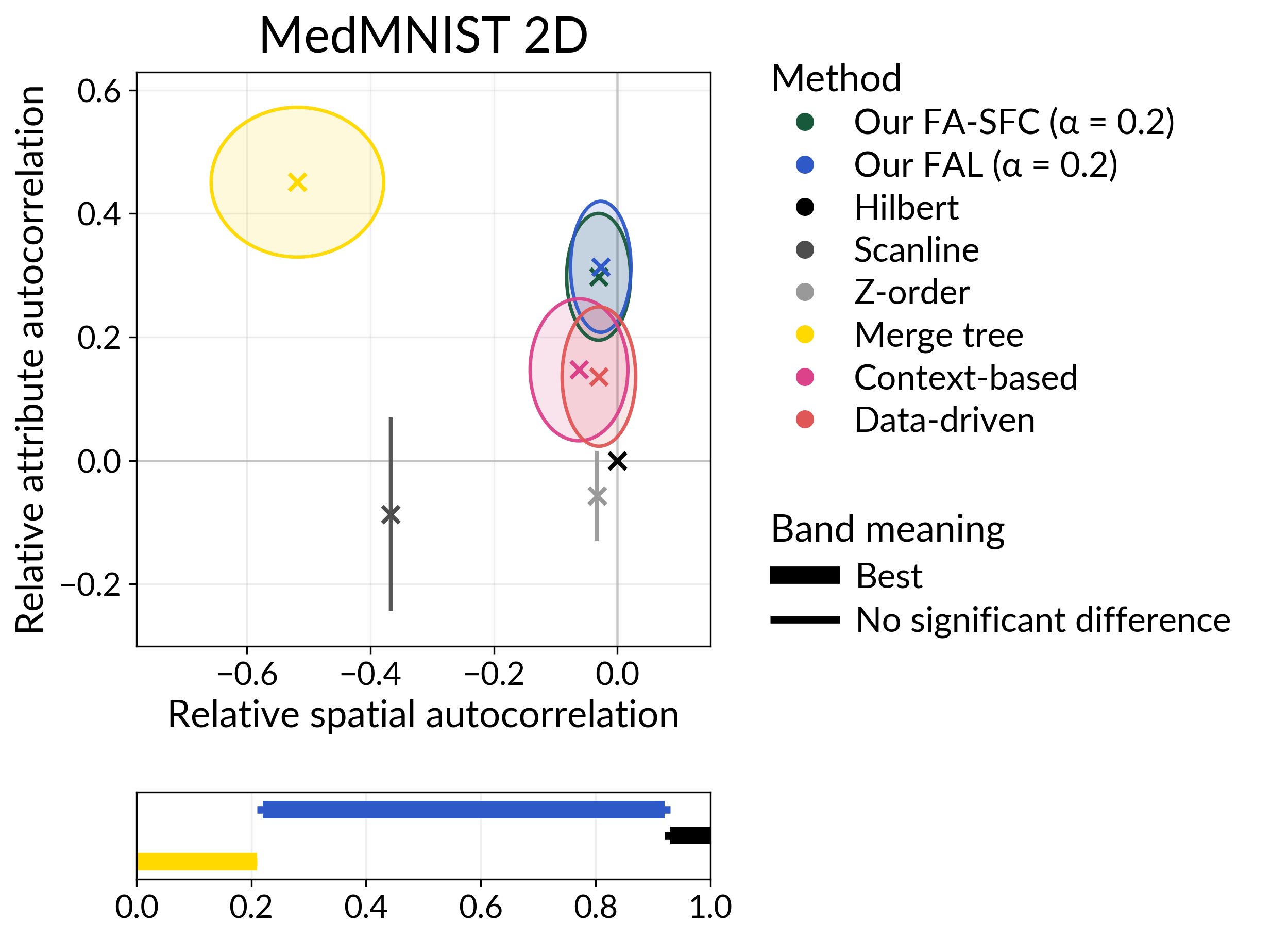}
    \caption{Trade-off plots for the 2D MedMNIST datasets.}
    \label{fig:results_medmnist}
\end{figure}

\begin{figure}[htb!]
    \centering
    \includegraphics[width=1\linewidth]{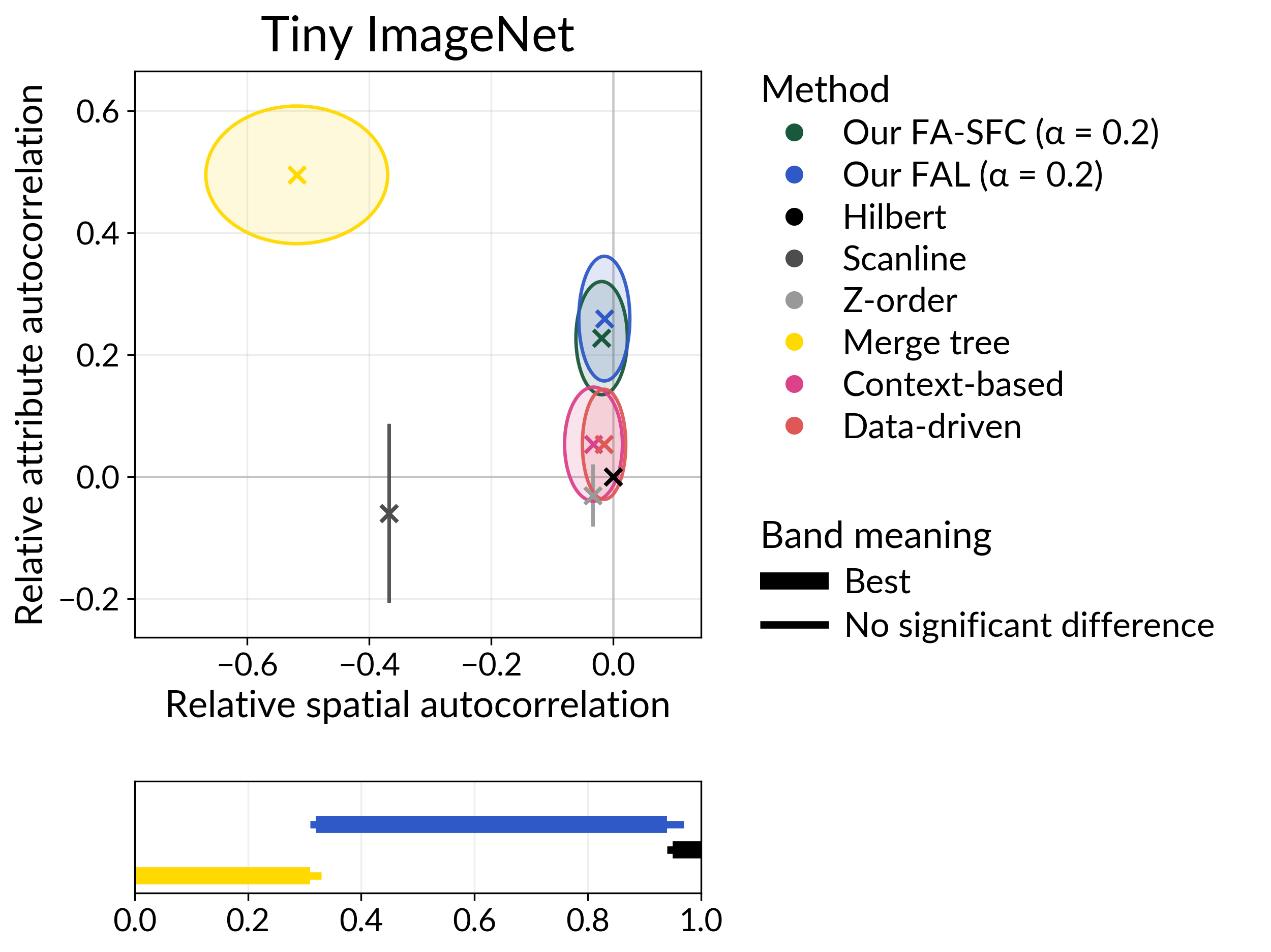}
    \caption{Trade-off plots for the Tiny ImageNet dataset.}
    \label{fig:results_tiny_imagenet}
\end{figure}

\begin{figure}[htb!]
    \centering
    \includegraphics[width=1\linewidth]{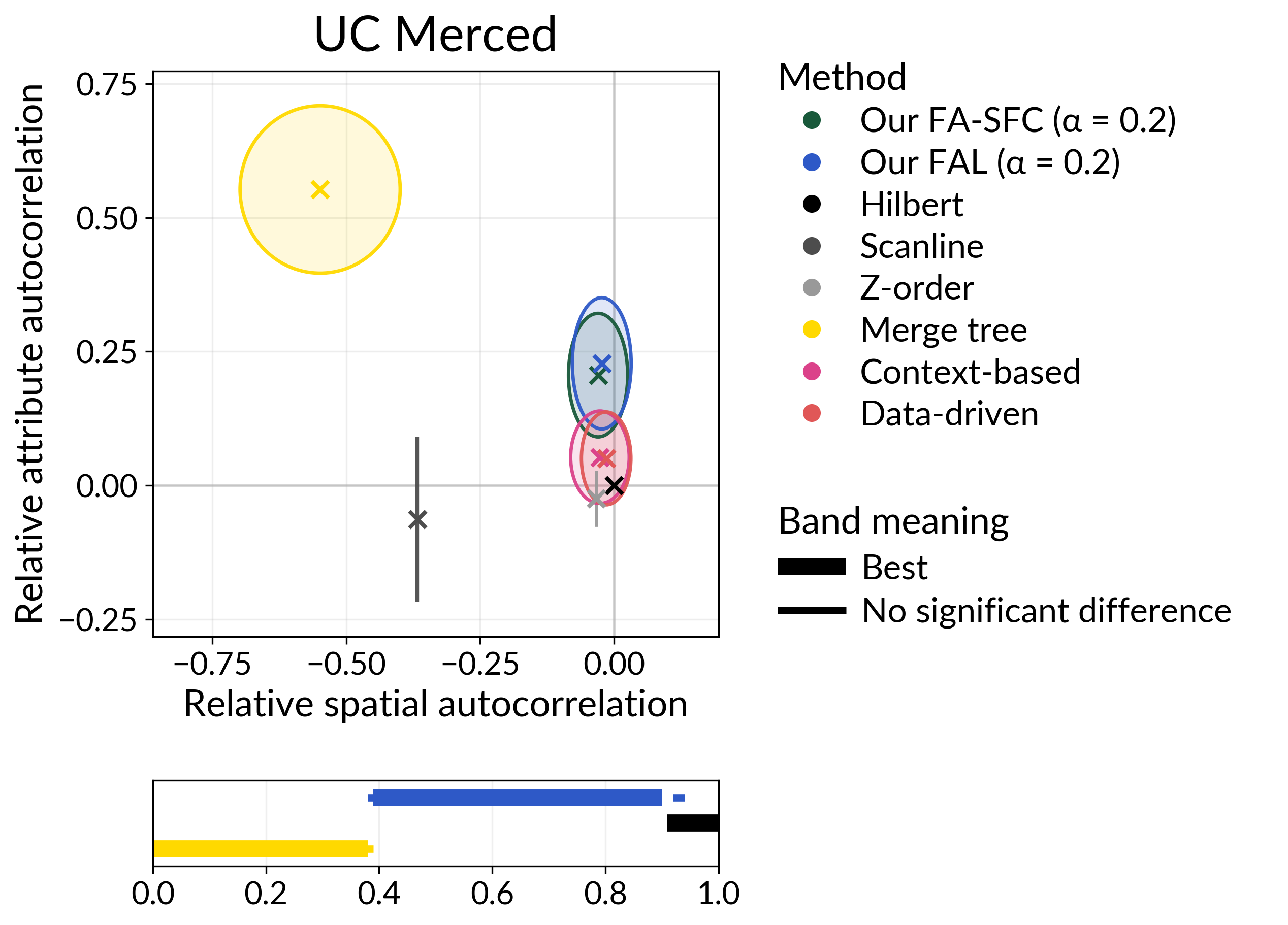}
    \caption{Trade-off plots for the UC Merced Land Use dataset.}
    \label{fig:results_uc_merced}
\end{figure}

\Cref{fig:results_fashion_mnist,fig:results_medmnist,fig:results_tiny_imagenet,fig:results_uc_merced} show the trade-off plots for the individual 2D datasets, which the main text aggregates into a single plot. The results discussed there are largely dataset-independent.

\begin{figure*}[htb!]
    \centering
    \includegraphics[width=1\linewidth]{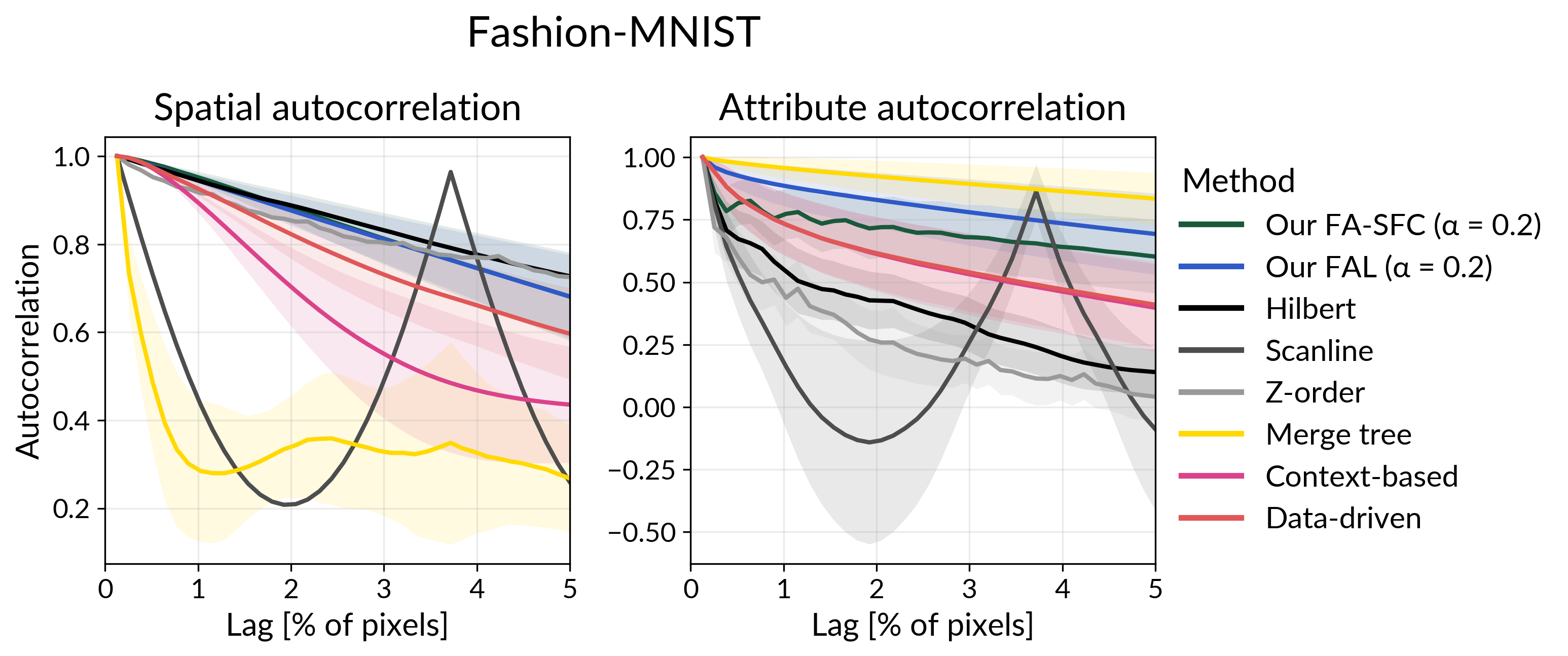}
    \caption{Full autocorrelation curves for the Fashion-MNIST dataset. The x-axis gives the sequence shift, the y-axis the autocorrelation score computed as Pearson correlation.}
    \label{fig:autocorr_curves_fashion_mnist}
\end{figure*}

\begin{figure*}[htb!]
    \centering
    \includegraphics[width=1\linewidth]{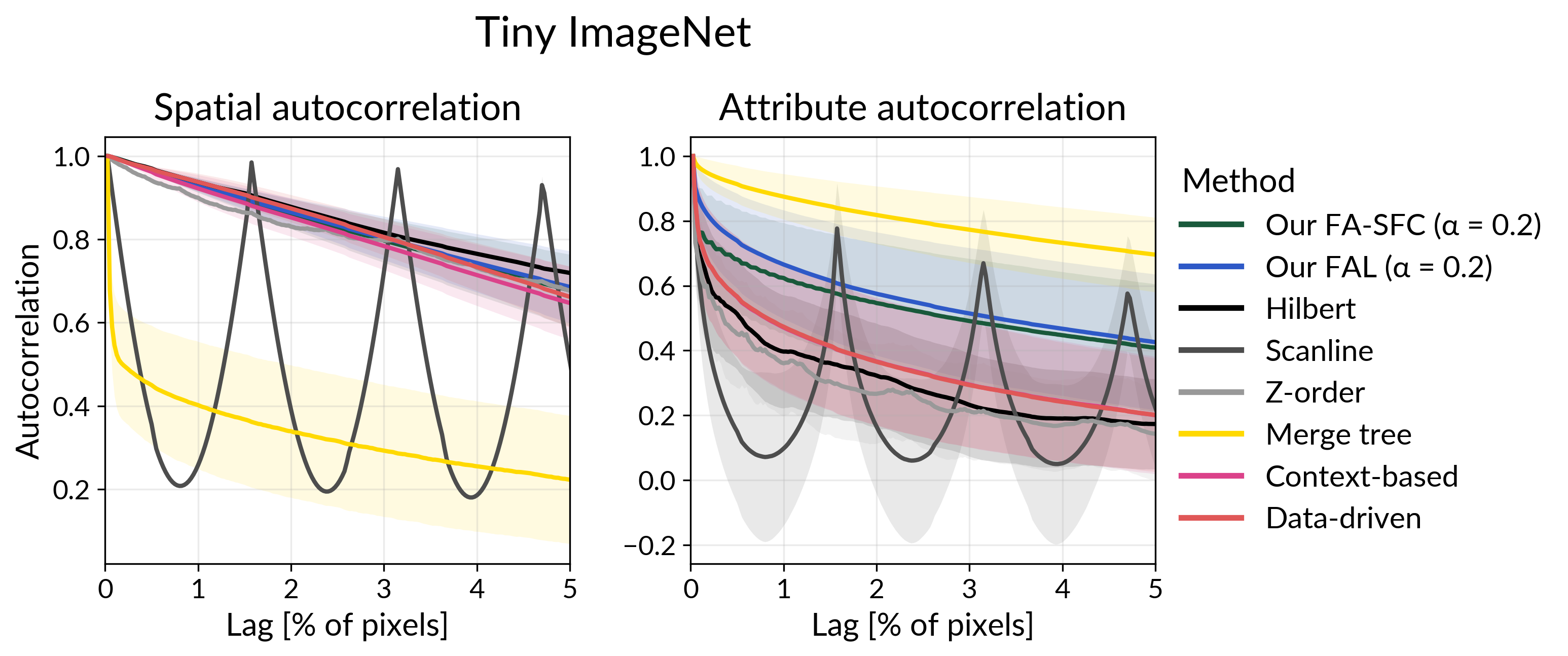}
    \caption{Full autocorrelation curves for the Tiny ImageNet dataset.
    The x-axis gives the sequence shift, the y-axis the autocorrelation score computed as Pearson correlation.}
    \label{fig:autocorr_curves_tiny_imagenet}
\end{figure*}

\begin{figure*}[htb!]
    \centering
    \includegraphics[width=1\linewidth]{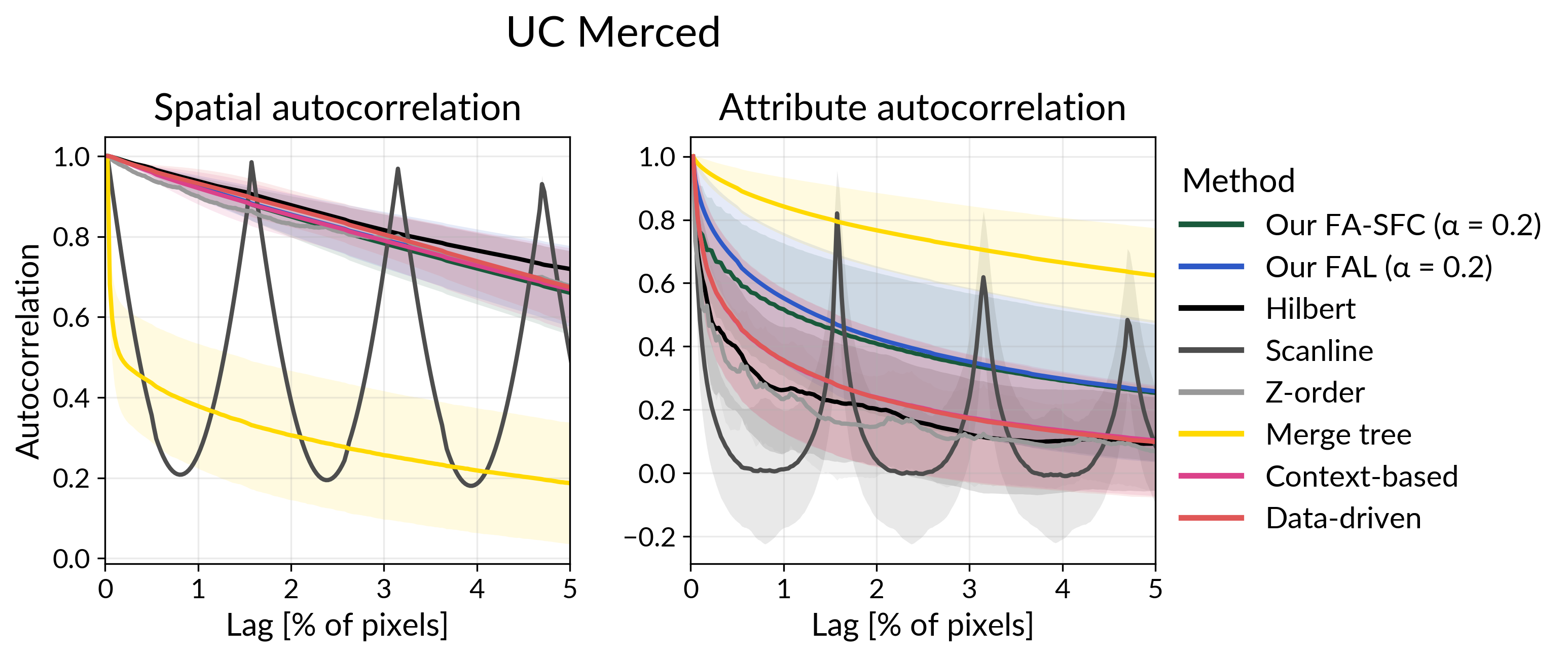}
    \caption{Full autocorrelation curves for the UC Merced Land Use dataset.
    The x-axis gives the sequence shift, the y-axis the autocorrelation score computed as Pearson correlation.}
    \label{fig:autocorr_curves_uc_merced}
\end{figure*}

\begin{figure*}[htb!]
    \centering
    \includegraphics[width=1\linewidth]{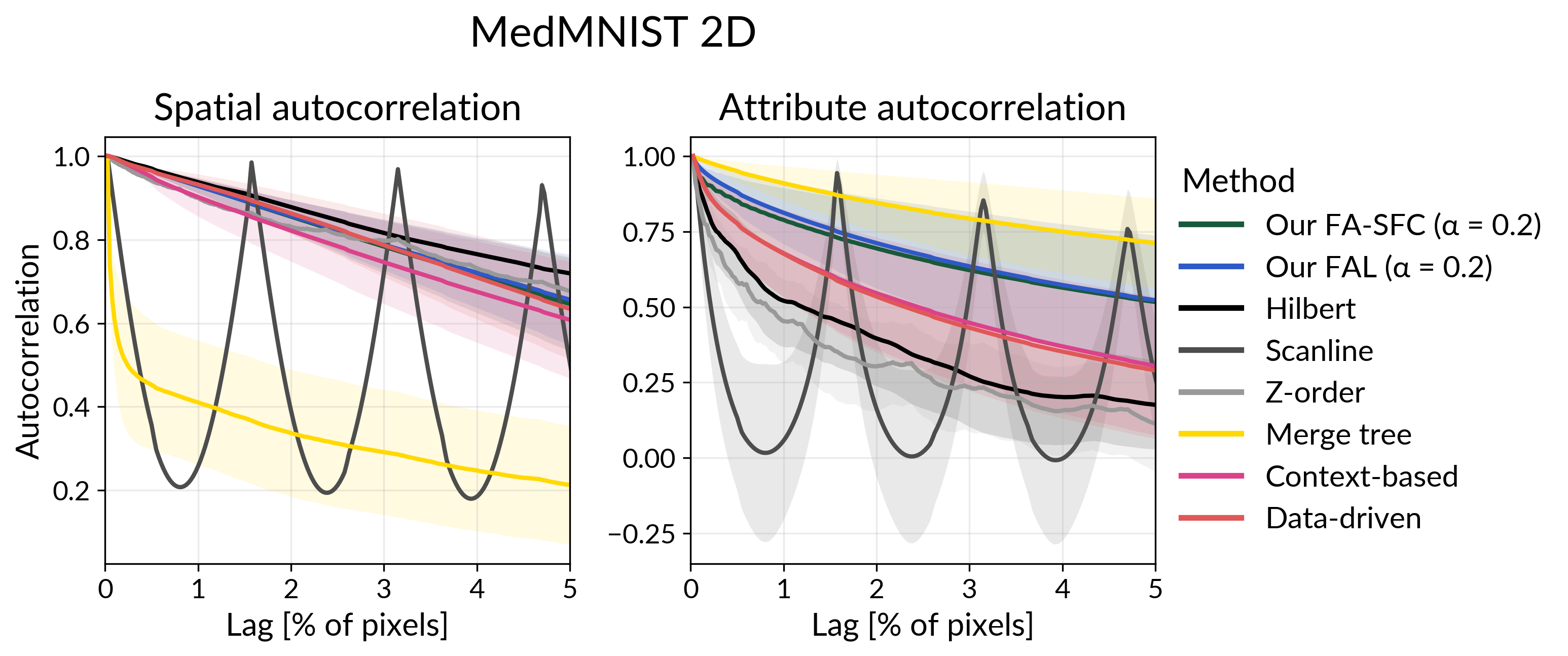}
    \caption{Full autocorrelation curves for the 2D MedMNIST datasets.
    The x-axis gives the sequence shift, the y-axis the autocorrelation score computed as Pearson correlation.}
    \label{fig:autocorr_curves_medmnist2d}
\end{figure*}

\begin{figure*}[htb!]
    \centering
    \includegraphics[width=1\linewidth]{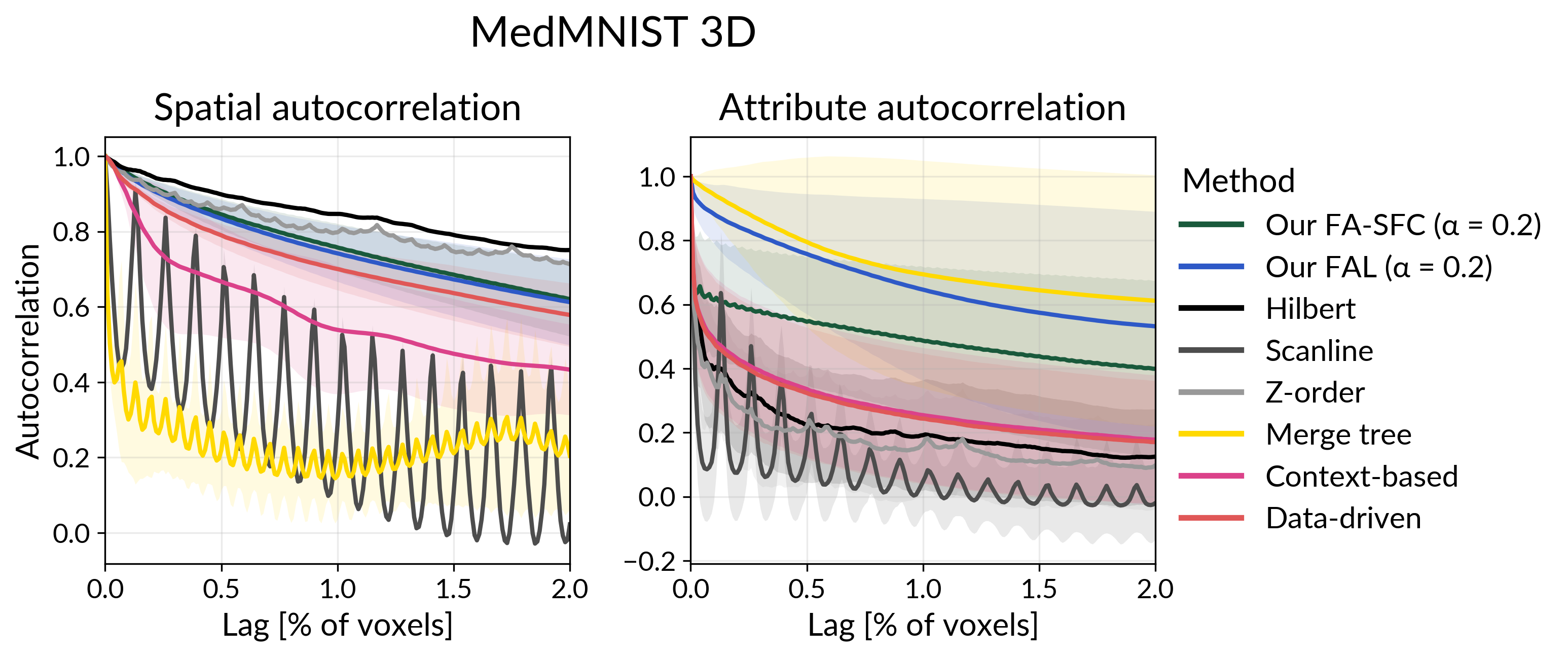}
    \caption{Full autocorrelation curves for the 3D MedMNIST datasets.
    The x-axis gives the sequence shift, the y-axis the autocorrelation score computed as Pearson correlation.}
    \label{fig:autocorr_curvesmedmnist3d}
\end{figure*}

\Cref{fig:autocorr_curves_fashion_mnist,fig:autocorr_curves_tiny_imagenet,fig:autocorr_curves_medmnist2d,fig:autocorr_curves_uc_merced} show the full autocorrelation curves for the 2D datasets, and \cref{fig:autocorr_curvesmedmnist3d} those for the 3D MedMNIST subsets. The sequence shift is on the x-axis and the Pearson correlation on the y-axis, with the mean drawn as a thick line and a band spanning $\pm 1$ standard deviation. They motivate the trade-off plots of the main text: the curves do not relate the two measures directly, which makes methods hard to compare across both.

\Cref{tab:significance} lists the paired two-sided Wilcoxon signed-rank tests on the per-image
  scores. The results show that all differences in the attribute and spatial coherence we discussed in the main text are significant.

\begin{table}[htb]
  \centering
  \small
  \caption{2D and 3D scalar fields: Paired two-sided Wilcoxon signed-rank tests on the per-image scores, comparing our methods to every other method. 
  Results for the scalar field dataset tests. $\bar{\Delta}$: mean difference (ours $-$ other, as reported in the text), $p$: Holm-corrected over all tests of this table, $r$: matched-pairs rank-biserial correlation (positive: ours higher). $^\dagger$: not significant at $0.05$.}
  \label{tab:significance}
  \setlength{\tabcolsep}{3.5pt}
  \begin{tabular}{l rrr rrr}
    \toprule
     & \multicolumn{3}{c}{Attribute coherence} & \multicolumn{3}{c}{Spatial coherence} \\
    \cmidrule(lr){2-4}\cmidrule(lr){5-7}
    \multicolumn{7}{l}{\textit{All 2D datasets}} \\
    FAL vs. & $\bar{\Delta}$ & $p$ & $r$ & $\bar{\Delta}$ & $p$ & $r$ \\
    \quad FA-SFC & $+0.043$ & $1.2\times10^{-226}$ & $+0.71$ & $+0.003$ & $3.5\times10^{-4}$ & $+0.08$ \\
    \quad Hilbert & $+0.307$ & $<10^{-300}$ & $+1.00$ & $-0.020$ & $5.1\times10^{-76}$ & $-0.41$ \\
    \quad Scanline & $+0.396$ & $<10^{-300}$ & $+1.00$ & $+0.345$ & $<10^{-300}$ & $+1.00$ \\
    \quad Z-order & $+0.363$ & $<10^{-300}$ & $+1.00$ & $+0.010$ & $1.2\times10^{-40}$ & $+0.30$ \\
    \quad Merge tree & $-0.199$ & $<10^{-300}$ & $-1.00$ & $+0.504$ & $<10^{-300}$ & $+1.00$ \\
    \quad Context-based & $+0.192$ & $<10^{-300}$ & $+1.00$ & $+0.059$ & $1.3\times10^{-160}$ & $+0.60$ \\
    \quad Data-driven & $+0.193$ & $<10^{-300}$ & $+1.00$ & $+0.014$ & $2.4\times10^{-32}$ & $+0.27$ \\
    \midrule
    FA-SFC vs. & $\bar{\Delta}$ & $p$ & $r$ & $\bar{\Delta}$ & $p$ & $r$ \\
    \quad Hilbert & $+0.264$ & $<10^{-300}$ & $+1.00$ & $-0.023$ & $6.4\times10^{-96}$ & $-0.46$ \\
    \quad Scanline & $+0.353$ & $<10^{-300}$ & $+1.00$ & $+0.342$ & $<10^{-300}$ & $+1.00$ \\
    \quad Z-order & $+0.320$ & $<10^{-300}$ & $+1.00$ & $+0.006$ & $4.4\times10^{-25}$ & $+0.23$ \\
    \quad Merge tree & $-0.242$ & $<10^{-300}$ & $-1.00$ & $+0.500$ & $<10^{-300}$ & $+1.00$ \\
    \quad Context-based & $+0.149$ & $<10^{-300}$ & $+0.99$ & $+0.056$ & $6.3\times10^{-132}$ & $+0.54$ \\
    \quad Data-driven & $+0.150$ & $<10^{-300}$ & $+1.00$ & $+0.011$ & $4.1\times10^{-19}$ & $+0.20$ \\
    \midrule
    \multicolumn{7}{l}{\textit{All 3D datasets}} \\
    FAL vs. & $\bar{\Delta}$ & $p$ & $r$ & $\bar{\Delta}$ & $p$ & $r$ \\
    \quad FA-SFC & $+0.175$ & $7.8\times10^{-36}$ & $+0.99$ & $-0.012$ & $1.5\times10^{-5}$ & $-0.35$ \\
    \quad Hilbert & $+0.459$ & $3.3\times10^{-36}$ & $+1.00$ & $-0.092$ & $6.9\times10^{-34}$ & $-0.96$ \\
    \quad Scanline & $+0.599$ & $3.3\times10^{-36}$ & $+1.00$ & $+0.448$ & $3.3\times10^{-36}$ & $+1.00$ \\
    \quad Z-order & $+0.494$ & $3.3\times10^{-36}$ & $+1.00$ & $-0.056$ & $8.5\times10^{-19}$ & $-0.71$ \\
    \quad Merge tree & $-0.058$ & $1.7\times10^{-8}$ & $-0.45$ & $+0.520$ & $3.3\times10^{-36}$ & $+1.00$ \\
    \quad Context-based & $+0.386$ & $3.3\times10^{-36}$ & $+1.00$ & $+0.171$ & $1.6\times10^{-25}$ & $+0.83$ \\
    \quad Data-driven & $+0.397$ & $3.3\times10^{-36}$ & $+1.00$ & $+0.037$ & $2.2\times10^{-17}$ & $+0.67$ \\
    \midrule
    FA-SFC vs. & $\bar{\Delta}$ & $p$ & $r$ & $\bar{\Delta}$ & $p$ & $r$ \\
    \quad Hilbert & $+0.284$ & $3.3\times10^{-36}$ & $+1.00$ & $-0.080$ & $6.6\times10^{-34}$ & $-0.96$ \\
    \quad Scanline & $+0.424$ & $3.3\times10^{-36}$ & $+1.00$ & $+0.460$ & $3.3\times10^{-36}$ & $+1.00$ \\
    \quad Z-order & $+0.319$ & $3.3\times10^{-36}$ & $+1.00$ & $-0.044$ & $1.7\times10^{-18}$ & $-0.70$ \\
    \quad Merge tree & $-0.233$ & $5.1\times10^{-29}$ & $-0.89$ & $+0.532$ & $3.3\times10^{-36}$ & $+1.00$ \\
    \quad Context-based & $+0.210$ & $3.3\times10^{-36}$ & $+1.00$ & $+0.183$ & $1.2\times10^{-31}$ & $+0.93$ \\
    \quad Data-driven & $+0.222$ & $3.3\times10^{-36}$ & $+1.00$ & $+0.049$ & $2.9\times10^{-27}$ & $+0.86$ \\
    \bottomrule
  \end{tabular}
\end{table}

\section{Trade-off Plot for the Multivariate Data}

\begin{figure*}[htb!]
    \centering
    \includegraphics[width=1\linewidth]{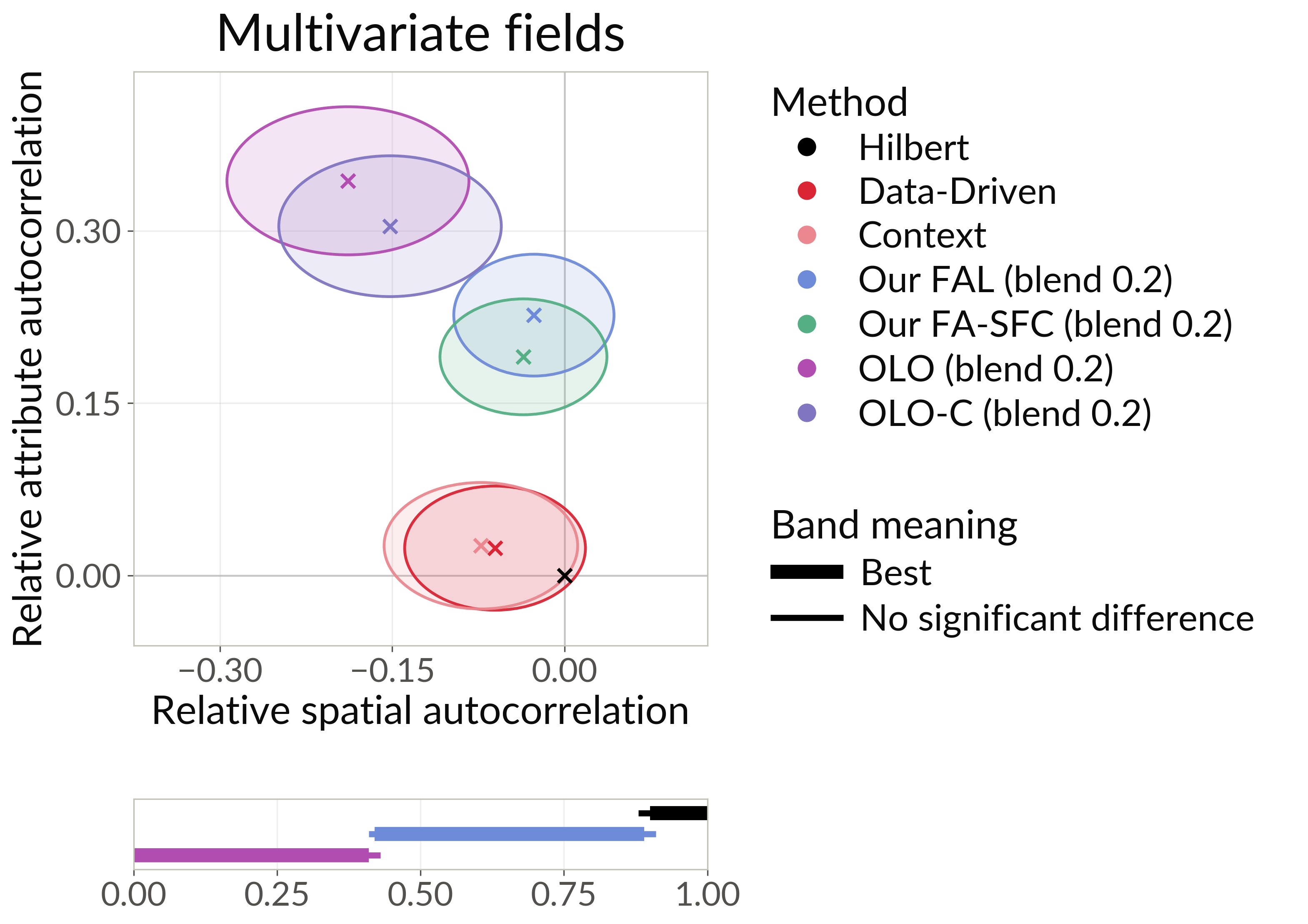}
    \caption{Trade-off plot for the synthetic multivariate fields.}
    \label{fig:results_multivariate_synthetic_data}
\end{figure*}

As discussed in the main text, \cref{fig:results_multivariate_synthetic_data} shows the trade-off plot for the synthetic multivariate fields. The significance tests are given in \cref{tab:significance_multivariate}.

\begin{table}[htb!]
  \centering
  \small
  \caption{Multivariate fields: paired two-sided Wilcoxon signed-rank tests
  on the per-field autocorrelation AUCs, comparing our methods to every
  other method.
  $\bar{\Delta}$: mean difference (ours $-$ other), $p$:
  Holm-corrected over all tests of this table, $r$: matched-pairs
  rank-biserial correlation (positive: ours higher). $^\dagger$: not
  significant at $0.05$. Both AUCs are relative to Hilbert; differences are unaffected by that shift.}
  \label{tab:significance_multivariate}
  \setlength{\tabcolsep}{3.5pt}
  \begin{tabular}{l rrr rrr}
    \toprule
     & \multicolumn{3}{c}{Attribute autocorr.} & \multicolumn{3}{c}{Spatial autocorr.} \\
    \cmidrule(lr){2-4}\cmidrule(lr){5-7}
    \multicolumn{7}{l}{\textit{Multivariate fields}} \\
    Our FAL (blend 0.2) vs. & $\bar{\Delta}$ & $p$ & $r$ & $\bar{\Delta}$ & $p$ & $r$ \\
    \quad Hilbert & $+0.227$ & $2.8\times10^{-82}$ & $+1.00$ & $-0.027$ & $2.1\times10^{-12}$ & $-0.37$ \\
    \quad Data-Driven & $+0.203$ & $2.8\times10^{-82}$ & $+1.00$ & $+0.034$ & $7.1\times10^{-14}$ & $+0.40$ \\
    \quad Context & $+0.201$ & $2.8\times10^{-82}$ & $+1.00$ & $+0.046$ & $2.8\times10^{-22}$ & $+0.51$ \\
    \quad Our FA-SFC (blend 0.2) & $+0.036$ & $3.3\times10^{-63}$ & $+0.87$ & $+0.009$ & $3.7\times10^{-4}$ & $+0.18$ \\
    \quad OLO (blend 0.2) & $-0.117$ & $4.5\times10^{-82}$ & $-1.00$ & $+0.162$ & $3.2\times10^{-79}$ & $+0.98$ \\
    \quad OLO-C (blend 0.2) & $-0.077$ & $1.7\times10^{-80}$ & $-0.99$ & $+0.125$ & $5.9\times10^{-74}$ & $+0.95$ \\
    \midrule
    Our FA-SFC (blend 0.2) vs. & $\bar{\Delta}$ & $p$ & $r$ & $\bar{\Delta}$ & $p$ & $r$ \\
    \quad Hilbert & $+0.190$ & $2.8\times10^{-82}$ & $+1.00$ & $-0.036$ & $1.7\times10^{-20}$ & $-0.49$ \\
    \quad Data-Driven & $+0.166$ & $2.8\times10^{-82}$ & $+1.00$ & $+0.025$ & $4.2\times10^{-8}$ & $+0.29$ \\
    \quad Context & $+0.164$ & $2.8\times10^{-82}$ & $+1.00$ & $+0.037$ & $6.9\times10^{-16}$ & $+0.43$ \\
    \quad OLO (blend 0.2) & $-0.153$ & $2.8\times10^{-82}$ & $-1.00$ & $+0.153$ & $3.2\times10^{-76}$ & $+0.96$ \\
    \quad OLO-C (blend 0.2) & $-0.114$ & $2.8\times10^{-82}$ & $-1.00$ & $+0.116$ & $1.3\times10^{-66}$ & $+0.90$ \\
    \bottomrule
  \end{tabular}
\end{table}

\section{Re-implementation Validation}
To apply the data-driven SFCs~\cite{data_driven} to multivariate fields, we re-implemented them in Python.
The only change concerns the edge weights: where the original computes them from the absolute difference of scalar values, our re-implementation uses the Euclidean distance between attribute vectors, which reduces to the original weights for scalar fields.
The context-based curves are obtained from the same re-implementation by setting the locality parameter to $0$.
We validated the re-implementation against the original MATLAB implementation, where both produced identical orderings.
Our code includes the re-implementation together with the validation script.

\section{Feature Coherence on Scalar Field Data}
\begin{figure*}[htb!]
    \centering
    \includegraphics[width=1\linewidth]{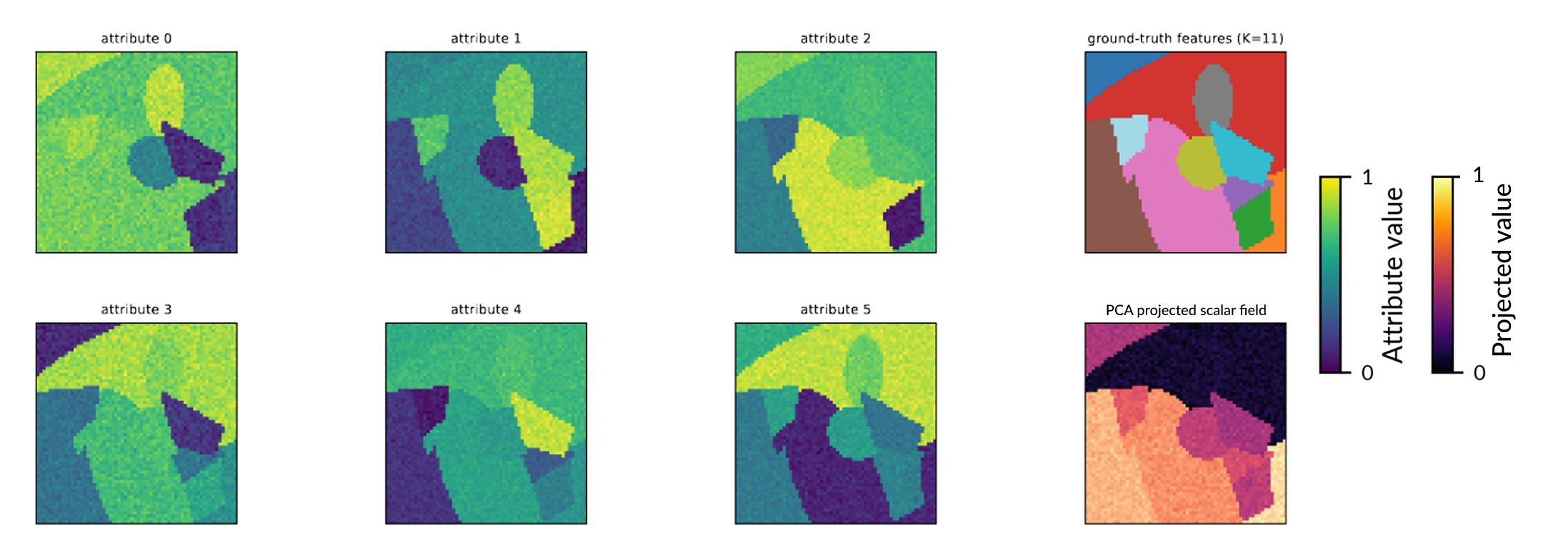}
    \caption{A six-dimensional synthetic field, converted to a scalar field using PCA.}
    \label{fig:scalar_field_features}
\end{figure*}

\begin{figure*}[htb!]
    \centering
    \includegraphics[width=1\linewidth]{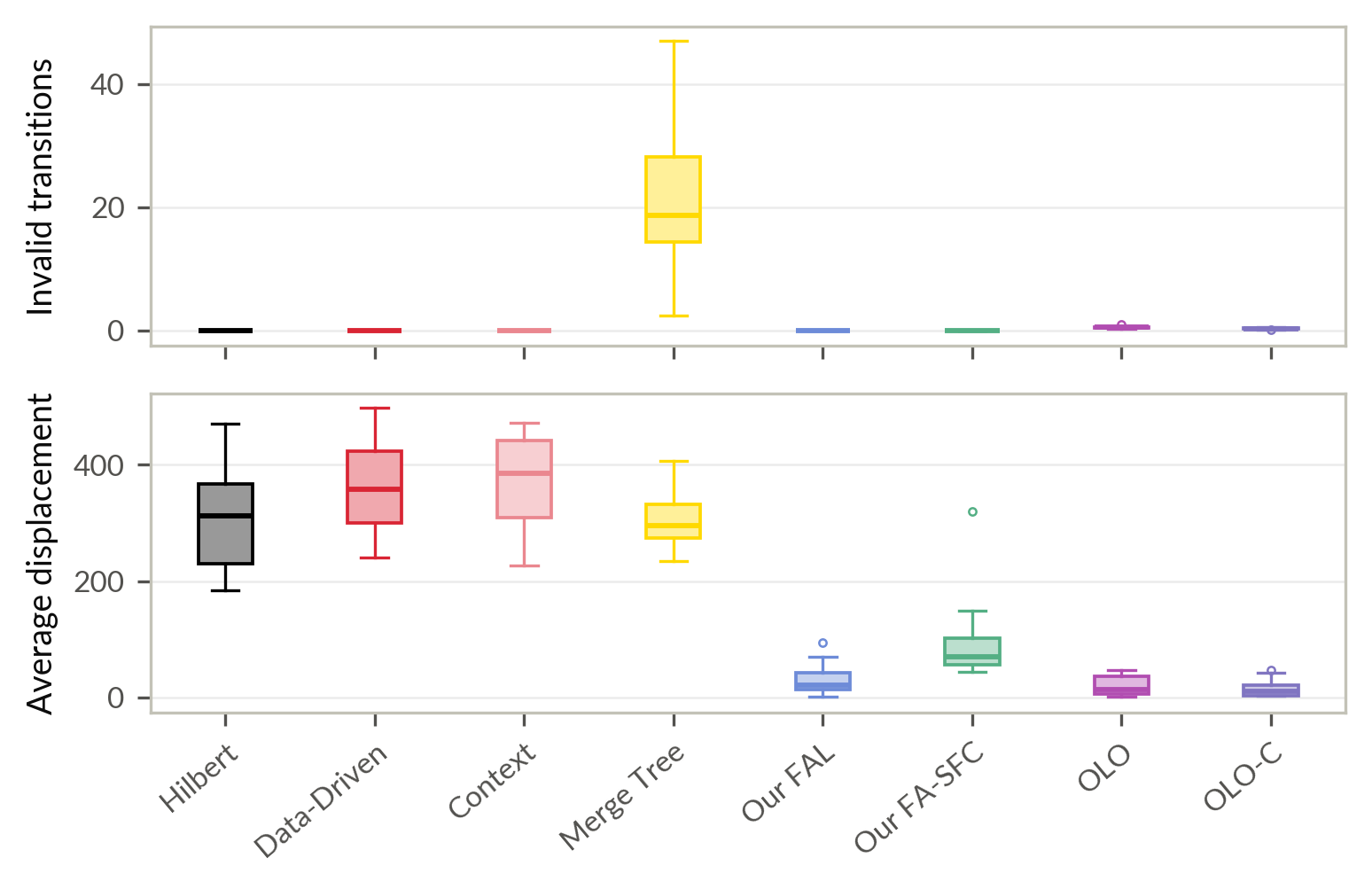}
    \caption{Feature coherence scores, \textit{invalid transitions} and \textit{average displacement}, on the synthetic scalar fields.}
    \label{fig:scalar_field_feature_scores}
\end{figure*}

The main text evaluates feature coherence on multivariate data.
To show that the results also hold for scalar data, we repeat the experiment with an otherwise identical setup, using the original implementation of the data-driven SFCs.
This also lets us include the merge-tree linearization, whose notion of feature rests on super- and sublevel sets ranked by persistence.
We derive scalar attributes from the six-dimensional synthetic fields using PCA, as illustrated in \cref{fig:scalar_field_features}, and report the resulting scores in \cref{fig:scalar_field_feature_scores}.
The merge tree reaches a median invalid-transition score of about 20 and a median displacement of about 300.
Since it is built on a different notion of feature, these scores do not indicate that it fails to preserve its own topological features, only that its segments do not coincide with the features underlying our measures.

\section{Tabular Results}
\Cref{tab:coherence_scalar} gives the exact numbers behind the two trade-off plots for the 2D and 3D datasets, and \cref{tab:coherence_multivariate} those behind the trade-off plot in \cref{fig:results_multivariate_synthetic_data}. \Cref{tab:feature_coherence} reports median, mean, and standard deviation for both feature coherence measures on the multivariate data.

%% ---------------------------------------------------------------
%% Table 1 -- exact values behind the 2D/3D coherence figure of the main text
%% ---------------------------------------------------------------
\begin{table*}[t]
\centering
\caption{Coherence of all methods on the 2D and 3D datasets, relative to the
Hilbert curve. $\Delta c_s$ and $\Delta c_a$ are the mean spatial and attribute
coherence with one standard deviation, i.e.\ the centre and the axes of the
ellipses in the coherence scatter plots of the main text. The last column
gives the range of $\beta$ over which a method attains the highest mean
combined score, with the range over which it is not significantly worse than
the best in parentheses (paired Wilcoxon signed-rank tests, Holm-corrected
over all weightings and comparisons), i.e.\ the thick and thin lines of the
corresponding $\beta$-sweep. Methods that are never best or competitive carry
no interval. $^*$In 2D, FAL is significantly worse than the best method at
the single tested weightings $\beta = 0.28$ and $\beta = 0.94$ within this
range.}
\label{tab:coherence_scalar}
\begin{tabular}{lrrc rrc}
\toprule
 & \multicolumn{3}{c}{2D} & \multicolumn{3}{c}{3D} \\
\cmidrule(lr){2-4}\cmidrule(lr){5-7}
Method & $\Delta c_s$ & $\Delta c_a$ & best $\beta$ (band) & $\Delta c_s$ & $\Delta c_a$ & best $\beta$ (band) \\
\midrule
Our FAL      & $-0.020 \pm 0.048$ & $\phantom{-}0.307 \pm 0.128$ & $0.29$--$0.93$ ($0.27$--$0.95$)$^*$ & $-0.092 \pm 0.070$ & $\phantom{-}0.460 \pm 0.183$ & $0.11$--$0.83$ ($0.11$--$0.84$) \\
Our FA-SFC   & $-0.023 \pm 0.050$ & $\phantom{-}0.264 \pm 0.108$ & --- & $-0.080 \pm 0.058$ & $\phantom{-}0.284 \pm 0.108$ & --- \\
\midrule
Hilbert      & $\phantom{-}0.000$ & $\phantom{-}0.000$ & $0.94$--$1.00$ ($0.94$--$1.00$) & $\phantom{-}0.000$ & $\phantom{-}0.000$ & $0.84$--$1.00$ ($0.82$--$1.00$) \\
Scanline     & $-0.365 \pm 0.004$ & $-0.089 \pm 0.166$ & --- & $-0.540 \pm 0.000$ & $-0.140 \pm 0.164$ & --- \\
Z-order      & $-0.030 \pm 0.005$ & $-0.056 \pm 0.069$ & --- & $-0.036 \pm 0.000$ & $-0.035 \pm 0.041$ & --- \\
Merge tree   & $-0.524 \pm 0.139$ & $\phantom{-}0.506 \pm 0.125$ & $0.00$--$0.28$ ($0.00$--$0.28$) & $-0.612 \pm 0.124$ & $\phantom{-}0.516 \pm 0.247$ & $0.00$--$0.10$ ($0.00$--$0.16$) \\
Context-based& $-0.080 \pm 0.101$ & $\phantom{-}0.115 \pm 0.118$ & --- & $-0.264 \pm 0.137$ & $\phantom{-}0.073 \pm 0.066$ & --- \\
Data-driven  & $-0.034 \pm 0.057$ & $\phantom{-}0.114 \pm 0.117$ & --- & $-0.129 \pm 0.048$ & $\phantom{-}0.062 \pm 0.058$ & --- \\
\bottomrule
\end{tabular}
\end{table*}

%% ---------------------------------------------------------------
%% Table 2 -- exact values behind \cref{fig:results_multivariate_synthetic_data}
%% ---------------------------------------------------------------
\begin{table*}[t]
\centering
\caption{Coherence on the $500$ synthetic multivariate fields, relative to the
Hilbert curve, i.e.\ the values behind \cref{fig:results_multivariate_synthetic_data}.
Columns as in \cref{tab:coherence_scalar}.}
\label{tab:coherence_multivariate}
\begin{tabular}{lccc}
\toprule
Method & $\Delta c_s$ & $\Delta c_a$ & best $\beta$ (band) \\
\midrule
Our FAL       & $-0.027 \pm 0.070$ & $\phantom{-}0.227 \pm 0.053$ & $0.42$--$0.89$ ($0.41$--$0.91$) \\
Our FA-SFC    & $-0.036 \pm 0.073$ & $\phantom{-}0.190 \pm 0.050$ & --- \\
\midrule
Hilbert       & $\phantom{-}0.000$ & $\phantom{-}0.000$           & $0.90$--$1.00$ ($0.88$--$1.00$) \\
Context-based & $-0.073 \pm 0.084$ & $\phantom{-}0.026 \pm 0.055$ & --- \\
Data-driven   & $-0.061 \pm 0.079$ & $\phantom{-}0.024 \pm 0.054$ & --- \\
OLO           & $-0.189 \pm 0.105$ & $\phantom{-}0.344 \pm 0.064$ & $0.00$--$0.41$ ($0.00$--$0.43$) \\
OLO-C         & $-0.152 \pm 0.097$ & $\phantom{-}0.304 \pm 0.061$ & --- \\
\bottomrule
\end{tabular}
\end{table*}

%% ---------------------------------------------------------------
%% Table 3 -- exact values behind the feature coherence boxplots of the main text
%% ---------------------------------------------------------------
\begin{table*}[t]
\centering
\caption{Feature coherence on the $500$ synthetic multivariate fields, i.e.\ the
boxplots reported in the main text. Lower is better for both measures.}
\label{tab:feature_coherence}
\begin{tabular}{lcccc}
\toprule
 & \multicolumn{2}{c}{Invalid transitions} & \multicolumn{2}{c}{Avg.\ displacement} \\
\cmidrule(lr){2-3}\cmidrule(lr){4-5}
Method & median & mean $\pm$ std & median & mean $\pm$ std \\
\midrule
Our FAL       & $0.000$ & $0.000 \pm 0.000$ & $\phantom{0}11.3$ & $\phantom{0}16.0 \pm 17.9$ \\
Our FA-SFC    & $0.000$ & $0.000 \pm 0.000$ & $\phantom{0}48.8$ & $\phantom{0}52.8 \pm 19.4$ \\
\midrule
Hilbert       & $0.000$ & $0.000 \pm 0.000$ & $264.1$ & $281.1 \pm 88.8$ \\
Data-driven   & $0.000$ & $0.000 \pm 0.000$ & $366.9$ & $372.8 \pm 91.2$ \\
Context-based & $0.000$ & $0.000 \pm 0.000$ & $366.1$ & $368.8 \pm 88.5$ \\
OLO           & $0.462$ & $0.456 \pm 0.120$ & $\phantom{00}0.0$ & $\phantom{00}1.2 \pm \phantom{0}5.2$ \\
OLO-C         & $0.313$ & $0.319 \pm 0.091$ & $\phantom{00}0.0$ & $\phantom{00}2.3 \pm 10.4$ \\
\bottomrule
\end{tabular}
\end{table*}

\end{document}